\documentclass[letterpaper,twocolumn,10pt]{article}
\usepackage{usenix2019_v3}

\usepackage{tikz}
\usepackage{graphicx}
\usepackage{subcaption}
\usetikzlibrary{arrows.meta,positioning,calc,matrix,decorations.pathreplacing}

\usepackage{comment}
\usepackage{tikz}
\usepackage{amsmath}
\usepackage{booktabs}
\usepackage{graphicx}          
\usepackage{algorithm}
\usepackage{algpseudocode}
\usepackage{subcaption}
\usepackage{balance}
\usepackage{makecell}
\usepackage{xcolor}
\usepackage{float}  
\usepackage{caption}
\usepackage{wrapfig}
\usepackage{xcolor}
\usepackage{soul}
\usepackage{xspace}
\usepackage{enumitem}
\usepackage{multirow}
\usepackage{makecell}
\usepackage{graphicx}
\usepackage{subcaption}
\usepackage{makecell}
\usepackage{tabularx}
\usepackage{array}
\usepackage{colortbl}

\usepackage{pgfplots}
\usepgfplotslibrary{groupplots}
\pgfplotsset{compat=1.18}

\definecolor{hbmblue}{RGB}{0,92,170}
\definecolor{nohbmred}{RGB}{190,40,40}

\definecolor{layerzero}{RGB}{0,92,170}
\definecolor{layerone}{RGB}{210,105,30}
\definecolor{layertwo}{RGB}{0,135,110}
\definecolor{layerthree}{RGB}{145,70,160}

\usepackage{etoolbox}
\usepackage[textsize=tiny,textwidth=1.4cm]{todonotes}
\definecolorseries{test}{rgb}{grad}[rgb]{.95,.55,.55}{11,11,17}
\resetcolorseries[10]{test}
\newcommand{\addtodoeditor}[1]{%
  \colorlet{#1}{test!!+!50}
  \expandafter\def\csname#1\endcsname##1{%
    \todo[color=#1,]{\sffamily\textbf{\uppercase{#1}:} ##1}\xspace%
  }
  \expandafter\newcommand\csname#1i\endcsname [1]{%
    \todo[inline,color=#1]{\sffamily\textbf{\uppercase{#1}:} {##1}}\xspace%
  }
}
\forcsvlist\addtodoeditor{dl,ka,ar}

\newcommand{\system}{CONVA}

\ifdefined\pdfobjcompresslevel
\fi
\ifdefined\pdfcompresslevel
\fi

\begin{document}
\setlength{\textfloatsep}{9pt}
\title{SmartNIC-Accelerated Object Access for Distributed NVMe Storage}

\author{
\begin{tabular}{c}
{\Large
Nehal Baganal Krishna \quad
Kenny Albes \quad
Daniel Lohmann \quad
Amr Rizk} \\[0.7em]
{\large Leibniz University Hannover} \\[0.2em]
{\large Hannover, Germany}
\end{tabular}
}


\maketitle 

\begin{abstract}

Distributed applications increasingly rely on NVMe SSDs to store large collections of objects, making efficient data movement between storage and the network critical to application performance.
Applications such as volumetric video streaming and Mixture-of-Experts (MoE) inference exhibit this access pattern, requiring efficient translation of network-level object requests into SSD operations.
Conventional storage architectures rely on host-side software to perform this translation and orchestrate NVMe access.
Even kernel-bypass frameworks such as DPDK/SPDK still involve the CPU in request processing and storage management, limiting the efficiency of fine-grained remote object access.

We present \system{}, a SmartNIC-based system that enables composable networked NVMe storage through direct, object-aware SSD access.
\system{} separates network-level object processing from device-level NVMe operations and implements both on the SmartNIC to translate incoming object requests directly into SSD operations.
By moving object management, request scheduling, and NVMe command execution into the SmartNIC, \system{} enables remote requests to directly trigger SSD operations without host CPU intervention in the data path.
Furthermore, \system{} supports the composition of multiple SSD-backed workers into a distributed storage system, allowing requests to be served locally or redirected to the appropriate storage node.

We prototype \system{} on an FPGA-based SmartNIC and evaluate it using two representative applications: volumetric live streaming and MoE inference.
For volumetric streaming, \system{} achieves up to $\sim4\times$ higher throughput and reduces access latency by up to $75\%$ compared to DPDK/SPDK.
For MoE inference, \system{} reduces overall inference time by up to $26\%$.
\end{abstract}

\section{Introduction}
\label{sec:Introduction}

Moving data in and out of NVMe-based storage is a critical performance bottleneck for distributed data center and edge applications~\cite{BurruNVMeCXL,MarinosDiskCryptNet}. 
A common pattern for workloads that experience this bottleneck is that servers must keep a very large set of objects on NVMe storage near the network path, but only need to access a small number of objects for each request.
This becomes even more challenging when the object set is distributed over multiple servers~\cite{nvidia_gpudirect_storage, wessels1997icp, nvidia_gpudirect_rdma, nakamura2020p2pdma, bergman2018spin}.
A major underlying issue is that SSD access is usually controlled by host software, which translates an incoming data packet into a block request that is then submitted through the kernel's NVMe driver.
This leads to the following question: \textit{Can we accelerate the response from the network interaction to the NVMe access without involving the kernel?} 


SmartNICs are attractive in this setting as they place programmable logic close to the network.
Prior work has shown that SmartNICs can offload application logic and improve latency for distributed services~\cite{liu2019_ipipe,phothilimthana2018_floem,panic-osdi20}. 
However, the memory available directly on network devices is orders of magnitude smaller~\cite{amdU55C,nvidiablue3,intelTofino} than the data needed by large object set applications~\cite{colibri,kerbl2023_3dgs,yang2024_4dgs}.  
Such sets are commonly stored on local NVMe SSDs attached to the host.

\begin{figure}[t]
  \centering
    \includegraphics[
      width=\columnwidth]{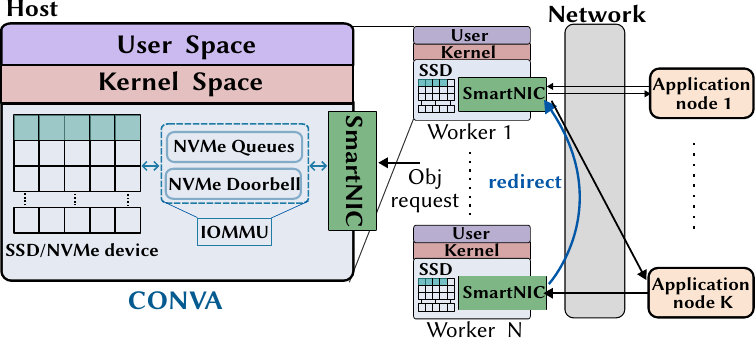}
    \caption{Composing NVMe with direct SmartNIC-SSD access using \system{}. \textit{SSD control is moved from the User/Kernel space to the SmartNIC}, which also tracks object states and controls network transmissions.
    \system{} establishes a direct SmartNIC-SSD datapath by using the IOMMU to map the required NVMe structures into a shared I/O address space.
    Beyond remote NVMe access, \system{} can execute object-specific processing on the SmartNIC and act as a redirection proxy for non-local objects.}
    \label{fig:motivation-highlevel}
\end{figure}

We consider two heterogeneous workloads that exhibit this access pattern, namely, (i) a 3D video streaming edge application (3DGS) and (ii) an LLM inference application with significant NVMe utilization patterns (Colibri). 
These seemingly different workloads essentially instantiate the same abstract system model.
Dynamic 3D Gaussian Splatting (3DGS)~\cite{kerbl2023_3dgs} edge applications store large scene data in a progressive-quality data structure~\cite{lapisgs}. They return selected parts of those scenes to different remote application nodes (clients) upon request.  
Similarly, Mixture-of-Experts (MoE) inference systems store a large number of objects, i.e., experts, and use sparse routing to activate only a subset of experts for each token.
This allows for very large parameter counts without executing the full model on every token~\cite{lepikhin2021_gshard,fedus2022_switch,rajbhandari2022_deepspeed_moe}. 
In Colibri, a large number of these experts reside on NVMe storage and are fetched on demand~\cite{colibri}.

In this work, we present \system{}, a SmartNIC-managed NVMe composition system for dynamic object serving.
We equip the SmartNIC with \textit{three mechanisms} that allow composing NVMe systems via direct SSD control. 
\textit{First}, \system{} moves per-request SSD control from the host software into the SmartNIC access logic such that it issues NVMe read and write commands without kernel intervention.
\textit{Second}, the SmartNIC separates network-side object semantics from access commands through a control logic that essentially tracks object states on the SSD and can provide this information over the network for object state coherence and request rerouting. 
\textit{Finally}, the SmartNIC's network logic parses packets of request streams, controls the transmission rate towards application nodes, and reassembles the outgoing packets.

Fig.~\ref{fig:motivation-highlevel} shows the scenario of a composable NVMe system.
A number of application nodes send requests to an arbitrary set of \system{} workers that either process the requested object from the local SSDs while bypassing the kernel or redirect the requests to other \system{} workers if the object is not local.
We prototype \system{} on an AMD Alveo U55C and instantiate customizations for the considered workloads (\S\ref{sec:evaluation}). 

\noindent\textbf{Contributions.}
\begin{itemize}[leftmargin=13pt]
\vspace{-5pt}
\item We introduce \system{}, a system 
that moves per-request NVMe control from host software to the SmartNIC, allowing incoming network application requests to directly access the local NVMe storage.

\item \system{} provides an \textit{object-level storage abstraction} that separates application-level object operations from device-level NVMe commands, allowing applications to manipulate objects without managing low-level NVMe details.

\item We enable \textit{composable networked storage} across multiple SmartNIC--SSD workers, so that applications can access distributed objects without managing their placement.
%

\item We show that \system{} substantially improves the performance of workloads that access small, irregular subsets of objects from large SSD datasets such as 3D video streaming and MoE inference. 
\end{itemize}

\noindent\textbf{Evaluation Highlights.} \system{} accelerates the response times and throughput compared to DPDK/SPDK baselines across two diverse workloads (\textit{3D video streaming}~\cite{lapisgs,shi2026evogs,lts_3dgs} and \textit{MoE inference}~\cite{colibri}).
\system{} achieves up to $4\times$ higher throughput than DPDK/SPDK and a 75\,\% access latency reduction for 3D video streaming. For the MoE inference workload, it achieves up to a 26\,\% reduction in overall inference time and maintains expert retrieval rates unaffected by redirections for non-local objects.
For both workloads, \system{} eliminates the CPU load required by  DPDK/SPDK.

\section{\system{} Mechanisms}
\label{sec:overview}

\begin{figure}[t]
\centering
  \includegraphics[width=0.85\columnwidth]{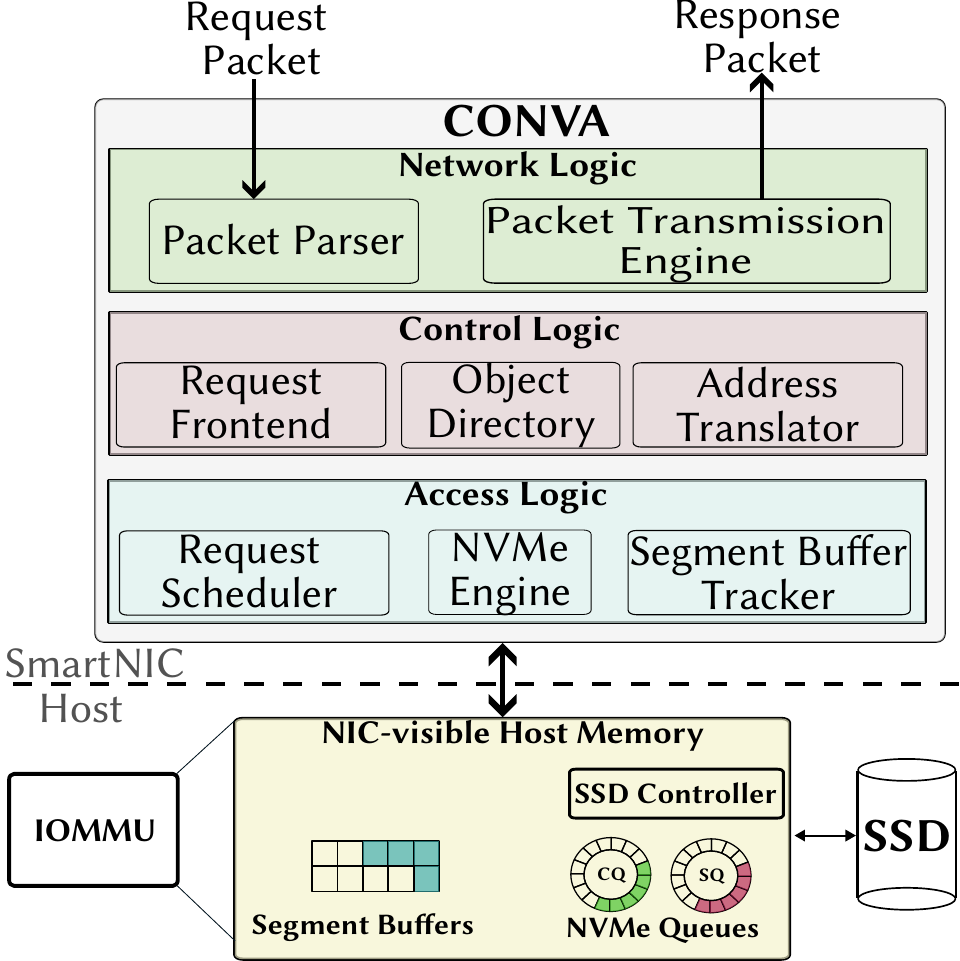}
  \caption{\system{} Architecture and embedded mechanisms: Control logic (\S\ref{sec:control_plane}), Access logic (\S\ref{sec:access_logic}), and Network logic (\S\ref{sec:network_logic}).}
  \label{fig:Architecture}
\end{figure}

Figure~\ref{fig:Architecture} shows the \system{} architecture which consists of three main components. The \textit{Network Logic} (NL) parses and classifies incoming packets and converts responses into packets for transmission to the application nodes. The \textit{Control Logic} (CL) maps application-level object manipulation to NVMe commands and optional CL computation. It also tracks the object status. The \textit{Access Logic} (AL), which includes the NVMe Engine and NIC-visible host memory, issues NVMe read/write commands and tracks their completion.

\noindent\textbf{Direct SSD Access through the SmartNIC NVMe Engine.}
\system{}'s NVMe engine provides access to the SSD through a shared host memory region.
It submits NVMe commands directly via DMA with no host CPU intervention.
As objects span multiple blocks on the SSD, the access logic tracks request completion through the state of block-level NVMe commands.
Finally, the access logic allows multiplexing and scheduling concurrent object requests. 


\noindent\textbf{Separation of Object-level abstraction from NVMe commands.} \system{}'s Control Logic manages SSD-stored data as application-level objects. It uses an \textit{Object Directory} (a hardware-based data structure) to track object metadata, such as availability, ownership, and storage layout. 
It translates object-level requests such as \texttt{store}, \texttt{fetch}, or \texttt{fetch-compute-store} into compiled NVMe commands that are optionally interleaved with application-specific SmartNIC-based computation primitives. 

\noindent\textbf{Transmission Control through Network Logic.}
\system{}'s Network Logic includes a transmission-control mechanism that paces worker responses to prevent application-side oversubscription, including incast when responses from multiple workers converge on the same application node~\cite{colibri}.
To this end, \system{} uses request-level token-bucket pacing, where
response packets are transmitted only when the corresponding request has sufficient tokens.
This transmission-control primitive can be combined with
SmartNIC-based~\cite{arashloo2020tonic, shashidhara2022flextoe} or receiver-side congestion-control mechanisms~\cite{montazeri2018homa,
handley2017ndp, cho2017expresspass, gao2015phost}.

\noindent\textbf{Device initialization and Host-bypass.}  Before steady-state operation begins, the host (i) initializes the NVMe queues, (ii) provisions memory buffers, (iii) installs IOMMU mappings, and (iv) programs the configuration registers used by the FPGA. The IOMMU restricts \system{} to these explicitly mapped host-memory regions, leaving the remaining host memory inaccessible. \system{} then uses the standard NVMe mechanisms of submission/completion queues and doorbells~\cite{nvme_spec,spdk_nvme_submit}, but updates these structures directly. As a result, the host CPU is entirely bypassed during steady-state NVMe command execution.


\section{\system{} Control Logic}
\label{sec:control_plane}

\begin{figure}[t]
\centering
\includegraphics[width=0.8\columnwidth]{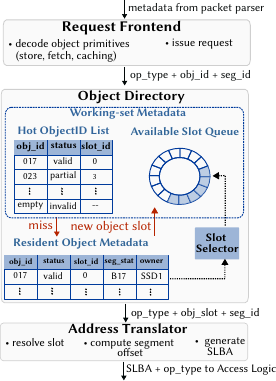}
\caption{\system{} control logic for object-level storage. The request frontend supplies operation metadata to the object directory. The directory checks on-chip fast working-set metadata and falls back to resident object metadata on a miss. It provides object records and layout metadata to the address translator.}
\label{fig:smartdma-control-plane}
\end{figure}

\system{} provides object-level control on the SmartNIC to remote application nodes. The Control Logic has two tasks: \textit{first}, it processes object-level requests, and \textit{second}, it translates these requests into SSD access descriptors for the Access Logic. As shown in Fig.~\ref{fig:smartdma-control-plane}, a \textit{Request Frontend} and an \textit{Address Translator} implement these tasks, while an \textit{Object Directory} maintains the metadata required to locate and manipulate objects on the SSD. This separates application-level object processing from NVMe command execution,  described in §~\ref{sec:access_logic}.


\noindent\textbf{Object Representation.} \system{} represents application data, such as video chunks, file regions, 3DGS frames, or MoE experts, as logical \textit{objects}. Each object occupies an \textit{object slot}, i.e., a contiguous SSD region of size $S_{\mathrm{obj}}$, and is divided into segments matching the storage block size.



The \textbf{Request Frontend} interprets requests received from the Network Logic, including the \texttt{OpType} and operation-specific metadata. It determines if a request requires SSD access or only modifies object metadata on the SmartNIC.



The \textbf{Object Directory (\texttt{ObjDir})} maintains the metadata required to locate and track objects stored on the SSD. It separates this metadata into \textit{Working-Set Object Metadata}, which accelerates latency-critical accesses to active objects, and \textit{Resident Object Metadata}, which maintains the state of all objects on the SSD. The working set contains a hot-\texttt{ObjectID} list and a queue of available object slots, while the resident metadata maintains a mapping of objects to slots as well as segment availability and object ownership.


A request first checks the working set and falls back to the resident metadata on a miss. For a \texttt{store}, the \texttt{ObjDir} allocates a slot for a new object and records arriving segments. For a \texttt{fetch}, a local lookup returns the \texttt{SlotID} $i_{\mathrm{obj}}$, whereas a remote lookup returns the owner worker for redirection. If no mapping exists, the object is reported as unavailable.

The \textbf{Slot Selector} provides reusable slots to the \texttt{ObjDir}. It first selects unused or invalidated slots and, once these are exhausted, applies a replacement policy. Our implementation uses FIFO replacement, however, other policies~\cite{mattson1970evaluation,fofack2014ttl, Che,zhang2024sieve} can be incorporated without changing the \texttt{ObjDir} interface. 

The \textbf{Address Translator} converts a validated object request into an SSD access descriptor. Given the \texttt{SlotID} $i_{\mathrm{obj}}$, the object base address is $ B_{\mathrm{obj}} = B_{\mathrm{store}} + i_{\mathrm{obj}} S_{\mathrm{obj}}, $ where $B_{\mathrm{store}}$ denotes the base address of the SSD storage region and $S_{\mathrm{obj}}$ the size of an object slot. 
The requested \texttt{SegmentID} or segment range determines the corresponding segment address, which is converted into the Segment Logical Block Address (SLBA) given to the Access Logic.
The Access Logic uses this SLBA to issue the NVMe command. Write completions return to the Control Logic to update the object and segment states.
The object interface can support variable-size objects by replacing the fixed \texttt{SlotID} with an extent pointer describing one or more contiguous SSD regions.

\section{\system{} Access Logic}
\label{sec:access_logic}

Once the Control Logic produces an SSD access descriptor, the Access Logic submits the corresponding low-level NVMe operations via the host-resident I/O queues.
More complex object manipulations can be expressed as sequences of fetch, compute, and store primitives, thereby composing Control Logic and Access Logic operations.

\begin{figure}[t]
\centering
\includegraphics[width=\columnwidth]{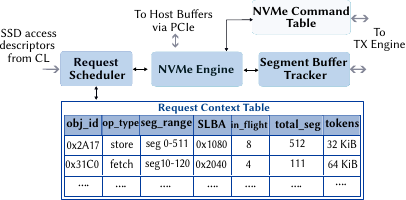}
\caption{\system{} Access Logic. The request scheduler multiplexes active requests into NVMe commands. 
The NVMe engine issues and tracks these commands and the segment buffer tracker manages the host-side segment buffers used for data transfer.}
\label{fig:access_logic}
\end{figure}

As shown in Fig.~\ref{fig:access_logic}, the Access Logic consists of three blocks:
(i) a \textit{Request Scheduler} that tracks object requests and schedules their NVMe commands,
(ii) an \textit{NVMe Engine} that issues and tracks completion of these commands, and
(iii) a \textit{Segment-Buffer Tracker} that manages the host memory used for data transfers.

\noindent\textbf{Scheduling object requests.} The Request Scheduler allocates a context for each SSD access request and tracks its remaining segments and outstanding NVMe commands (cf. \S\ref{app:al_details}).
Since a single object request may generate multiple commands, issuing all commands from one request consecutively can cause head-of-line blocking, particularly when completed reads are paced by the network logic (cf. \S\ref{sec:network_logic}).
Hence, the scheduler maintains an active set of requests that have remaining segments and have not exceeded their per-request limit of in-flight commands.
It selects commands from this set in round-robin order, thereby multiplexing concurrent object requests at the NVMe Engine.
Other scheduling policies can be incorporated without changing this mechanism~\cite{scully2018soap}.

\definecolor{engineLane}{HTML}{F8FEFA}
\definecolor{hostLane}{HTML}{F8FBFF}
\definecolor{ssdLane}{HTML}{FFFBF7}

\definecolor{engineBg}{HTML}{F0FDF4}
\definecolor{engineBorder}{HTML}{15803D}
\definecolor{engineText}{HTML}{14532D}

\definecolor{actionBg}{HTML}{F8FEFA}
\definecolor{actionBorder}{HTML}{16A34A}
\definecolor{actionText}{HTML}{14532D}

\definecolor{hostBg}{HTML}{FFFFFF}
\definecolor{hostBorder}{HTML}{475569}
\definecolor{hostText}{HTML}{334155}

\definecolor{payloadBg}{HTML}{F0F9FF}
\definecolor{payloadBorder}{HTML}{0369A1}
\definecolor{payloadText}{HTML}{075985}

\definecolor{sqBg}{HTML}{FFFBEB}
\definecolor{sqBorder}{HTML}{B45309}
\definecolor{sqText}{HTML}{78350F}

\definecolor{dbBg}{HTML}{FAF5FF}
\definecolor{dbBorder}{HTML}{6D28D9}
\definecolor{dbText}{HTML}{4C1D95}

\definecolor{cqBg}{HTML}{F0FDFA}
\definecolor{cqBorder}{HTML}{0F766E}
\definecolor{cqText}{HTML}{134E4A}

\definecolor{ssdBg}{HTML}{FFFAF5}
\definecolor{ssdBorder}{HTML}{C2410C}
\definecolor{ssdText}{HTML}{7C2D12}

\definecolor{ctrlBg}{HTML}{FFFFFF}
\definecolor{ctrlBorder}{HTML}{475569}
\definecolor{ctrlText}{HTML}{334155}

\definecolor{dataBlue}{HTML}{2563EB}
\definecolor{cmdAmber}{HTML}{B45309}
\definecolor{bellPurple}{HTML}{7C3AED}
\definecolor{cplTeal}{HTML}{0F766E}

\tikzset{
    nvmefig/.style={
        font=\fontsize{6.4}{6.6}\selectfont,
        header/.style={
            draw,
            rounded corners=3pt,
            minimum width=2.55cm,
            minimum height=0.44cm,
            inner xsep=3pt,
            inner ysep=1pt,
            align=center,
            line width=0.9pt,
            font=\fontsize{6.4}{6.6}\selectfont\bfseries
        },
        actionbox/.style={
            draw=actionBorder,
            densely dashed,
            rounded corners=3pt,
            minimum width=2.15cm,
            minimum height=0.38cm,
            inner xsep=3pt,
            inner ysep=1pt,
            align=center,
            fill=actionBg,
            text=actionText,
            line width=0.85pt
        },
        hwbox/.style={
            draw,
            rounded corners=3pt,
            minimum width=2.25cm,
            minimum height=0.42cm,
            inner xsep=3pt,
            inner ysep=1pt,
            align=center,
            line width=0.85pt
        },
        dataflow/.style={->, line width=0.9pt, draw=dataBlue},
        cmdflow/.style={->, line width=0.9pt, draw=cmdAmber},
        bellflow/.style={->, line width=0.9pt, draw=bellPurple},
        cplflow/.style={->, line width=0.9pt, draw=cplTeal}
    }
}

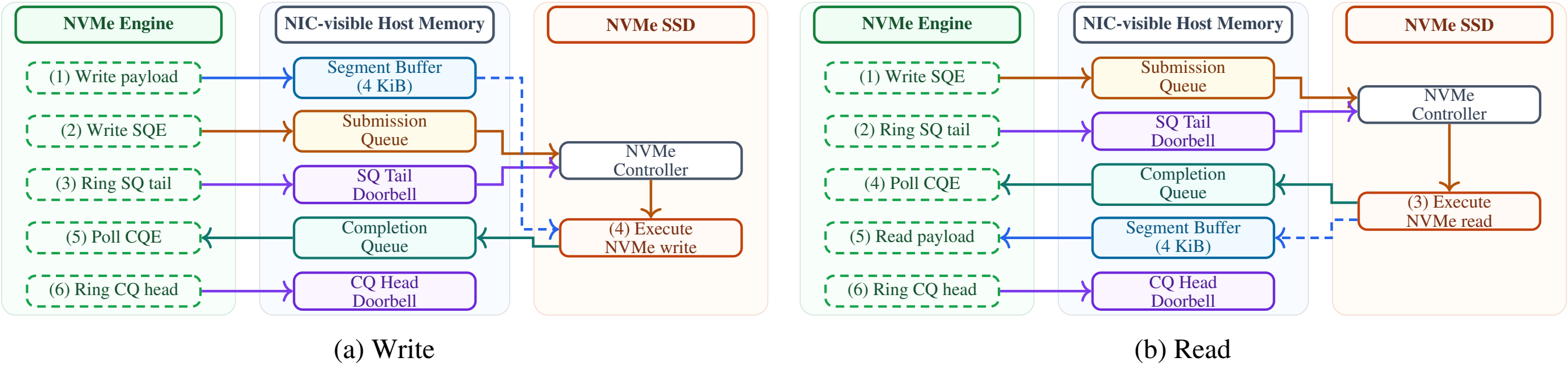
\begin{figure*}[t]
\centering
\begin{subfigure}[t]{0.49\textwidth}
\centering
\resizebox{\linewidth}{!}{%
\begin{tikzpicture}[nvmefig, yscale=0.66]
\coordinate (L) at (0,0);
\coordinate (M) at (3.3,0);
\coordinate (R) at (6.6,0);

\draw[fill=engineLane, draw=engineBorder!18, rounded corners=5pt, line width=0.35pt]
    (-1.45,0.42) rectangle (1.45,-5.45);
\draw[fill=hostLane, draw=hostBorder!18, rounded corners=5pt, line width=0.35pt]
    (1.75,0.42) rectangle (4.85,-5.45);
\draw[fill=ssdLane, draw=ssdBorder!18, rounded corners=5pt, line width=0.35pt]
    (5.15,0.42) rectangle (8.05,-5.45);

\node[header, fill=engineBg, draw=engineBorder, text=engineText]
    (eng) at (L) {NVMe Engine};
\node[header, fill=hostBg, draw=hostBorder, text=hostText]
    (mem) at (M) {NIC-visible Host Memory};
\node[header, fill=ssdBg, draw=ssdBorder, text=ssdText]
    (ssd) at (R) {NVMe SSD};

\node[hwbox, fill=payloadBg, draw=payloadBorder, text=payloadText]
    (buf) at ($(M)+(0,-1.00)$) {Segment Buffer\\(4 KiB)};
\node[hwbox, fill=sqBg, draw=sqBorder, text=sqText, minimum height=0.50cm]
    (sq) at ($(M)+(0,-2.00)$) {Submission\\Queue};
\node[hwbox, fill=dbBg, draw=dbBorder, text=dbText]
    (sqdb) at ($(M)+(0,-3.00)$) {SQ Tail\\Doorbell};
\node[hwbox, fill=cqBg, draw=cqBorder, text=cqText, minimum height=0.50cm]
    (cq) at ($(M)+(0,-4.00)$) {Completion\\Queue};
\node[hwbox, fill=dbBg, draw=dbBorder, text=dbText]
    (cqdb) at ($(M)+(0,-5.00)$) {CQ Head\\Doorbell};

\coordinate (Aleft) at ($(L)+(-1.15,0)$);
\node[actionbox, anchor=west] (a1) at ($(Aleft)+(0,-1.00)$) {(1) Write payload};
\node[actionbox, anchor=west] (a2) at ($(Aleft)+(0,-2.00)$) {(2) Write SQE};
\node[actionbox, anchor=west] (a3) at ($(Aleft)+(0,-3.00)$) {(3) Ring SQ tail};
\node[actionbox, anchor=west] (a5) at ($(Aleft)+(0,-4.00)$) {(5) Poll CQE};
\node[actionbox, anchor=west] (a6) at ($(Aleft)+(0,-5.00)$) {(6) Ring CQ head};

\node[hwbox, fill=ctrlBg, draw=ctrlBorder, text=ctrlText]
    (ctrl) at ($(R)+(0,-2.55)$) {NVMe\\Controller};
\node[hwbox, fill=ssdBg, draw=ssdBorder, text=ssdText]
    (exec) at ($(R)+(0,-4.00)$) {(4) Execute\\NVMe write};

\draw[dataflow] (a1.east) -- (buf.west);
\draw[cmdflow]  (a2.east) -- (sq.west);
\draw[bellflow] (a3.east) -- (sqdb.west);
\draw[cplflow]  (cq.west) -- (a5.east);
\draw[bellflow] (a6.east) -- (cqdb.west);

\coordinate (ctrlSqIn) at ($(ctrl.west)+(0,0.13)$);
\coordinate (ctrlDbIn) at ($(ctrl.west)+(0,-0.13)$);
\draw[cmdflow]  (sq.east) -- ++(0.32,0) |- (ctrlSqIn);
\draw[bellflow] (sqdb.east) -- ++(0.32,0) |- (ctrlDbIn);

\coordinate (execPayloadIn) at ($(exec.west)+(0,0.16)$);
\coordinate (execCplOut) at ($(exec.west)+(0,-0.16)$);
\coordinate (payloadElbow) at (5.00,-1.00);
\draw[dataflow, densely dashed] (buf.east) -- (payloadElbow) |- (execPayloadIn);
\draw[cmdflow] (ctrl.south) -- (exec.north);
\draw[cplflow] (execCplOut) -- ++(-0.32,0) |- (cq.east);
\end{tikzpicture}%
}
\caption{Write}
\label{fig:nvme_write_compact}
\end{subfigure}
\hfill
\begin{subfigure}[t]{0.49\textwidth}
\centering
\resizebox{\linewidth}{!}{%
\begin{tikzpicture}[nvmefig, yscale=0.66]
\coordinate (L) at (0,0);
\coordinate (M) at (3.3,0);
\coordinate (R) at (6.6,0);

\draw[fill=engineLane, draw=engineBorder!18, rounded corners=5pt, line width=0.35pt]
    (-1.45,0.42) rectangle (1.45,-5.45);
\draw[fill=hostLane, draw=hostBorder!18, rounded corners=5pt, line width=0.35pt]
    (1.75,0.42) rectangle (4.85,-5.45);
\draw[fill=ssdLane, draw=ssdBorder!18, rounded corners=5pt, line width=0.35pt]
    (5.15,0.42) rectangle (8.05,-5.45);

\node[header, fill=engineBg, draw=engineBorder, text=engineText]
    (eng) at (L) {NVMe Engine};
\node[header, fill=hostBg, draw=hostBorder, text=hostText]
    (mem) at (M) {NIC-visible Host Memory};
\node[header, fill=ssdBg, draw=ssdBorder, text=ssdText]
    (ssd) at (R) {NVMe SSD};

\node[hwbox, fill=sqBg, draw=sqBorder, text=sqText, minimum height=0.50cm]
    (sq) at ($(M)+(0,-1.00)$) {Submission\\Queue};
\node[hwbox, fill=dbBg, draw=dbBorder, text=dbText]
    (sqdb) at ($(M)+(0,-2.00)$) {SQ Tail\\Doorbell};
\node[hwbox, fill=cqBg, draw=cqBorder, text=cqText, minimum height=0.50cm]
    (cq) at ($(M)+(0,-3.00)$) {Completion\\Queue};
\node[hwbox, fill=payloadBg, draw=payloadBorder, text=payloadText]
    (buf) at ($(M)+(0,-4.00)$) {Segment Buffer\\(4 KiB)};
\node[hwbox, fill=dbBg, draw=dbBorder, text=dbText]
    (cqdb) at ($(M)+(0,-5.00)$) {CQ Head\\Doorbell};

\coordinate (Aleft) at ($(L)+(-1.15,0)$);
\node[actionbox, anchor=west] (a1) at ($(Aleft)+(0,-1.00)$) {(1) Write SQE};
\node[actionbox, anchor=west] (a2) at ($(Aleft)+(0,-2.00)$) {(2) Ring SQ tail};
\node[actionbox, anchor=west] (a4) at ($(Aleft)+(0,-3.00)$) {(4) Poll CQE};
\node[actionbox, anchor=west] (a5) at ($(Aleft)+(0,-4.00)$) {(5) Read payload};
\node[actionbox, anchor=west] (a6) at ($(Aleft)+(0,-5.00)$) {(6) Ring CQ head};

\node[hwbox, fill=ctrlBg, draw=ctrlBorder, text=ctrlText]
    (ctrl) at ($(R)+(0,-1.50)$) {NVMe\\Controller};
\node[hwbox, fill=ssdBg, draw=ssdBorder, text=ssdText]
    (exec) at ($(R)+(0,-3.50)$) {(3) Execute\\NVMe read};

\draw[cmdflow]  (a1.east) -- (sq.west);
\draw[bellflow] (a2.east) -- (sqdb.west);
\draw[cplflow]  (cq.west) -- (a4.east);
\draw[bellflow] (a6.east) -- (cqdb.west);

\coordinate (ctrlSqIn) at ($(ctrl.west)+(0,0.13)$);
\coordinate (ctrlDbIn) at ($(ctrl.west)+(0,-0.13)$);
\draw[cmdflow]  (sq.east) -- ++(0.32,0) |- (ctrlSqIn);
\draw[bellflow] (sqdb.east) -- ++(0.32,0) |- (ctrlDbIn);

\coordinate (execCplOut) at ($(exec.west)+(0,0.16)$);
\coordinate (execPayloadOut) at ($(exec.west)+(0,-0.16)$);
\draw[cmdflow] (ctrl.south) -- (exec.north);
\draw[dataflow, densely dashed] (execPayloadOut) -- ++(-0.32,0) |- (buf.east);
\draw[cplflow] (execCplOut) -- ++(-0.32,0) |- (cq.east);
\draw[dataflow] (buf.west) -- ++(-0.28,0) |- (a5.east);
\end{tikzpicture}%
}
\caption{Read}
\label{fig:nvme_read_compact}
\end{subfigure}
\caption{FPGA-driven NVMe command sequences: Dashed green boxes are actions performed by the NVMe Engine. In the write sequence, Physical Region Page Entry (PRP1) in the SQE points to the $4$~KiB segment buffer that the SSD reads. In the read sequence, PRP1 points to the destination segment buffer that the SSD fills before the engine polls the CQE and advances the CQ head doorbell.}
\label{fig:nvme_command_paths}
\vspace{-5pt}
\end{figure*}

\noindent\textbf{NVMe Engine.}
For each command, the NVMe engine (i) assigns a command ID (CID), (ii) allocates an entry in the NVMe Command Table, (iii) constructs the NVMe submission queue entry (SQE), and (iv) writes it to the submission queue (SQ) in host memory. 

Fig.~\ref{fig:nvme_command_paths} shows the NVMe command sequences for both \texttt{read} and \texttt{write} operations.
For a \texttt{write} command, the engine places the object segment in a host-side segment buffer referenced by the SQE.
Conversely, for a \texttt{read}, the SQE identifies the segment buffer into which the SSD places the requested data. 
The NVMe Engine then advances the SQ tail pointer and updates the SQ tail doorbell (an MMIO register), notifying the SSD of the new command.
The NVMe Engine polls the completion queue (CQ) until a valid completion queue entry (CQE) is observed and then validates it against the matching entry in the NVMe command table.
It marks the command as complete or failed and informs the \textit{Request Scheduler} (cf. Fig.~\ref{fig:access_logic}). 
A completed write reports to the Control Logic and informs the Segment-Buffer Tracker to release its memory. 
A completed read marks the segment buffer and command context as ready for the network logic to transmit the data.

\noindent\textbf{Host-side NVMe Structures.}
To execute NVMe commands, the Access Logic on the SmartNIC must interact with the NVMe SQs and CQs in host memory.
These are set up during initialization by the host and provided to the FPGA together with pre-allocated segment buffers via a NIC-visible host memory region.
\textit{During steady-state operation}, the SmartNIC directly accesses these structures without host CPU involvement.
The \textbf{Segment-Buffer Tracker} records which segment buffers are (i) free, (ii) allocated, (iii) in use by an outstanding command, or (iv) waiting for transmission.

The SQ and CQ doorbells require special treatment as they are MMIO registers on the NVMe controller and are exposed via the host's physical address space.
We give the NVMe Engine direct access by mapping the controller config region (BAR0) into the SmartNIC's I/O address space (IOAS).

\section{\system{} Network Logic}
\label{sec:network_logic}

The Network Logic is the interface between the application node and \system{}. In the direction from the application node to \system{}, the network logic receives packets and delivers parsed object metadata to the Control Logic. 
In the reverse direction, it handles the transmission control of outgoing packets. The Network Logic consists of a Packet Parser (\texttt{RX}) and a Packet Transmission Engine (\texttt{TX}) (cf. Fig.~\ref{fig:Architecture}).

The task of the \textbf{Packet Parser} is to convert a network-level packet into an object-level request to \system{}. 
To do this, it parses the incoming packet to extract the packet header, identifies the packet type, and produces the object-level metadata for the Control Logic.

The \textbf{Packet Transmission Engine} retrieves the payload intended for the application node from the segment buffer and transmits it. 
More importantly, it also controls the packet transmission rate.  
A \texttt{fetch} request may produce many response packets as the object can contain an arbitrary number of segments. 
If \system{} transmits all completed segments immediately, it may create a large burst of packets toward the application node, leading to packet loss, e.g., due to incast\footnote{We consider mechanisms for dealing with network congestion and contention-free approaches such as PFC~\cite{ieee8021qbb, zhu2015dcqcn} to be complementary. These can extend \system{} through SmartNIC blocks such as those in~\cite{arashloo2020tonic, shashidhara2022flextoe}.}. 
Hence, the Transmission Control regulates when the SSD read completions can leave the NIC by tagging the requests with \textit{release times}.
Essentially, \textit{transmission pacing} resembles receiver-side congestion control~\cite{gao2015phost} and is used here as such, i.e., each \texttt{fetch} request packet coming from the application node carries pacing parameters for that request such as a maximum send rate and initial burst credit. 
These (token bucket) parameters are stored in the request context (cf. \S\ref{sec:access_logic}) and are used by the Transmission Engine for all segments that belong to that request.
Segments are fetched from the segment buffer when enough tokens are available for a request. 
If not, and to prevent head-of-line blocking, the Transmission Engine jumps to the next request with enough tokens and completed segments waiting in the segment buffer. 
For the considered workloads, \texttt{store} requests do not generate network acknowledgments.
Their SSD completion is instead reported by the Access Logic to the Control Logic.

\section{Prototyping \system{}}
\label{sec:implementation}
We implement a prototype of \system{} as Register Transfer Level (RTL) on an FPGA-based accelerator card, an Alveo U55C~\cite{amdU55C}, capable of 100\,Gbps line-rate packet processing.
We use the AMD OpenNIC shell~\cite{xilinxOpenNIC}, which provides the
Ethernet datapath, a QDMA interface to the host, and a 250\,MHz user logic region for integrating \system{}'s RTL.
The control (\S\ref{sec:control_plane}), access (\S\ref{sec:access_logic}), and network logic (\S\ref{sec:network_logic}) communicate with the host and the NVMe device through the OpenNIC QDMA block. The host is running a customized 6.18 Linux kernel.

\noindent\textbf{Host-side initialization.}
A Rust user-space driver initializes the FPGA and NVMe controller, creates
the NVMe queues, and provisions the NIC-visible segment buffers.
All buffers are pre-populated to avoid I/O page faults on the data path.
We bind both devices through VFIO and place them in a shared IOAS using IOMMUFD, allowing the FPGA full access to the host-based data structures and the NVMe doorbells.
To map the doorbells (accessible through BAR0) into the FPGA's IOAS, we extend IOMMUFD to support mappings of VFIO-managed I/O-backed memory ranges.

For the FPGA to perform DMA, we use the pre-existing QDMA engine of Xilinx's QDMA IP.
Unlike regular QDMA, our FPGA executes DMA directly rather than the host CPU controlling it via command queues.
The driver sets up the required QDMA context once.
After initialization, the host CPU does not participate in steady-state object processing or NVMe command execution.

\noindent\textbf{Packet Format.}
\system{} uses a connectionless packet format with 304\,bits of
network-header fields following Ethernet and a \system{} packet-type
field that distinguishes store and fetch packets.
Store requests carry an ObjectID, SegmentID, and object segment, while fetch requests carry the ObjectID and a descriptor identifying the requested segment range or object subset.
Responses carry metadata to associate returned segments with the corresponding request.

\noindent\textbf{\texttt{ObjDir} Lookup Implementation.}
\S\ref{sec:control_plane} describes the two-tier metadata organization used by \texttt{ObjDir}. Here, we describe how the lookup is realized in RTL.
The Working-Set Object Metadata is kept in BRAM, while the complete Resident Object Metadata is stored in HBM.

The \textit{Hot ObjectID list} contains 256 entries organized as 64 sets with four ways per set.
An incoming ObjectID determines the BRAM set to access.
The lookup is implemented as a three-stage pipeline.
In the first stage, the \texttt{ObjDir} latches the request metadata and
computes the set index.
In the second stage, the four candidate entries of the selected set are read from BRAM in parallel into pipeline registers.
In the third stage, four comparators check the registered ObjectIDs and valid bits concurrently and return the corresponding object metadata and SlotID on a \textit{hit}.
A working-set \textit{miss} activates the resident-metadata path.
The \texttt{ObjDir} uses the ObjectID to search the HBM-based directory and retrieves the complete object record, including its SlotID, object state, segment state, and ownership information.

The \textit{Available Slot Queue} is maintained separately in BRAM as a circular FIFO, allowing a new object to obtain a free SlotID without scanning the resident metadata.
This organization keeps the common lookup to four parallel BRAM comparisons, while storing the metadata for the complete SSD-stored object set in HBM.
Thus, increasing the number of resident objects consumes HBM capacity without increasing the size of the latency-critical BRAM lookup structure.
It \textit{keeps the latency-critical lookup path short} enough to meet timing at the 250\,MHz clock.

\noindent\textbf{NVMe command execution.}
We implement \system{}'s NVMe Engine as a state machine that accesses host-based NVMe queues and segment buffers through QDMA.
The engine maintains the SQ and CQ pointers, CQ phase bit, CIDs, and an on-chip outstanding-command table indexed by CID, supporting up to 64 concurrent NVMe commands.
For each access, the RTL constructs the SQE, writes it to the SQ, and updates the doorbell.
Rather than polling CQEs individually, the engine fetches multiple consecutive CQEs per QDMA read and checks their phase bits together.
The returned CIDs identify the object request and segment buffer associated with each completed command.

\noindent\textbf{Transmission-control implementation.}
We maintain pacing state in a 64-entry Request Context Table (cf. Fig.~\ref{fig:access_logic}).
Each entry stores the token accumulator, a configured token rate and burst limit, and a state for ready responses.
The token accumulator uses fixed-point arithmetic and is updated every cycle at 250\,MHz.
The CID maps completed NVMe reads to their request contexts, and the TX datapath uses a round-robin hardware scheduler with ready-state and token comparators to select the next response to transmit.

\noindent\textbf{FPGA Resource Consumption.}
Tab.~\ref{tab:conva_resources} summarizes the FPGA resource
consumption of the \system{} user logic on the Alveo U55C, excluding
the OpenNIC shell.
The implementation uses only a small fraction of the available LUTs
and FFs, while most of the on-chip memory footprint comes from the
metadata structures in the Control Logic.
We report HBM separately because it is used both for metadata and for
the 3DGS-specific data path.

\begin{table}[t]
\centering
\caption{
FPGA resource utilization of \system{} on the Alveo U55C,
excluding the OpenNIC shell.
HBM reports allocated memory capacity.
}
\label{tab:conva_resources}
{\footnotesize
\renewcommand{\arraystretch}{1.08}
\setlength{\tabcolsep}{2.8pt}
\begin{tabular}{|l|c|c|c|c|c|c|}
\hline
\textbf{Component} &
\textbf{LUTs} &
\textbf{FFs} &
\textbf{BRAM} &
\textbf{URAM} &
\textbf{DSP} &
\textbf{HBM} \\
\hline
Network Logic
& 6K & 8K & 0 & 0 & 0 & -- \\
\hline
Control Logic
& 22K & 22K & 187 & 52 & 1 & 6\,MiB \\
\hline
Access Logic
& 17K & 48K & 0 & 0 & 5 & -- \\
\hline
\makecell[l]{3DGS HBM\\segment staging}
& 7K & 9K & 0 & 34 & 0 & 256\,MiB \\
\hline
Top-level
& 5K & 6K & 0 & 0 & 0 & -- \\
\hline
\makecell[l]{3DGS frame\\cache}
& -- & -- & -- & -- & -- & 6.73\,GiB \\
\hline
\textbf{Total fabric}
& \textbf{57K} &
\textbf{93K} &
\textbf{187} &
\textbf{86} &
\textbf{6} &
-- \\
\hline
\makecell[l]{\textbf{U55C fabric}\\\textbf{utilization}}
& \textbf{4.4\%} &
\textbf{3.6\%} &
\textbf{9.3\%} &
\textbf{9.0\%} &
\textbf{$<$0.1\%} &
-- \\
\hline
\end{tabular}
}
\end{table}
The Control Logic uses 6\,MiB of HBM for resident-object
and slot-owner metadata, while the latency-critical working-set metadata structures
remain in BRAM and URAM.
The 3DGS implementation additionally uses an HBM-based segment-staging
ring on the store path.
Incoming 3DGS packets carry 4\,KiB frame segments. The staging ring
temporarily buffers these segments in HBM and forwards compact
descriptors to the ObjDir and NVMe store path.
This decouples packet reception from metadata processing and NVMe
command execution without consuming large amounts of on-chip memory.
The ring contains $2^{16}$ 4\,KiB entries and therefore reserves
256\,MiB of HBM.

HBM is also used for the frame cache for the 3DGS workload (cf. Fig.~\ref{fig:3dgs_hbm_streams}).
Each complete frame is 137.8\,MiB, so retaining the 50 most recent
frames requires approximately 6.73\,GiB of HBM.
Including the 256\,MiB staging ring and the 6\,MiB metadata allocation,
the 3DGS configuration uses approximately 6.98\,GiB of HBM in total.







\section{Evaluation}
\label{sec:evaluation}
First, we describe the evaluation testbed, the measured metrics, and comparison baselines. 
The following microbenchmarks characterize the NVMe access (\S\ref{sec:nvme_microbenchmarks}). 
We structure the workload-specific evaluation to, first, study \system{} under concurrent object storage and retrieval (in \S\ref{sec:3dgs-eval}) and, second, evaluate MoE expert retrieval and the overhead of transparent expert placement across multiple \system{} workers (in \S\ref{sec:colibri}).


\noindent\textbf{Evaluation testbed setup.} Our testbed consists of two AMD Alveo U55C accelerator cards~\cite{amdU55C}, a $32\times100$\,Gbps Intel Tofino switch~\cite{intelTofino}, and dedicated application nodes.
We prototype \system{} on one Alveo installed on a host equipped with a Crucial T705 NVMe SSD.
As the Alveo U55C only supports PCIe Gen3 x16, the SmartNIC--host PCIe interface limits the DMA bandwidth available to \system{}.
Note that the SSD is connected via PCIe Gen5.
The host system runs on an AMD Zen5 9950X (16 Cores/32 Threads) with 96\,GiB of main memory.
All \system{} network traffic traverses the switch, which performs only packet forwarding and measurements.
We timestamp requests and their corresponding responses at the switch with nanosecond accuracy and track packet counts to derive the network metrics, i.e., request latency, throughput, and packet drops.
For the 3DGS workload, we produce the video frames using the second Alveo U55C in addition to issuing frame-store and layer-fetch requests at controlled rates. 
For the MoE inference workload, an \textit{application node without GPGPU} runs the inference workload and retrieves SSD-stored experts through \system{}.
Unless stated otherwise, all results are statistical averages over 30 independent runs.

\subsection{Host-Mediated NVMe Baseline}
\label{sec:host_baseline}

DPDK/SPDK provide a host-mediated comparison in which both networking and NVMe access already bypass the kernel.
DPDK provides polling-based packet transmission, while SPDK controls the NVMe SSD directly from user space.
As the host CPU remains responsible for per-request storage
processing, this allows isolating the overhead of host-side SSD command execution compared to \system{}, which moves NVMe control into the SmartNIC RTL datapath.
We preserve object and packet operations in the baseline control and network logic. 
We choose a DPDK/SPDK baseline instead of RDMA~\cite{infiniband_spec, rocev2_spec} or NVMe-over-Fabrics~\cite{nvmeof-1-1a} as these provide memory- or block-level interfaces rather than \system{}'s object-level interface.
Without an additional object-to-storage translation layer and an optional coherence function for multiplexing access from different application nodes, they are incompatible with the two considered workloads.

\noindent\textbf{NVMe Proxy.}
The baseline uses a host-based user-space proxy built on DPDK and SPDK.
The proxy receives requests through the OpenNIC shell's two network
interfaces over PCIe, with each interface serviced by a dedicated polling CPU core.
The cores share no request state, including SPDK queues, providing a
lock-free data path.
For each received packet burst, the proxy translates requests into NVMe operations and submits them through SPDK.
It then polls for completed commands, updates the corresponding request state, and generates replies for completions observed in that polling cycle.
Failed SPDK operations or missing payloads produce an error response.
Throughout the evaluation, we refer to this as the DPDK baseline.



\begin{figure}[t]
\begin{center}
    \includegraphics[width=1.07\linewidth]{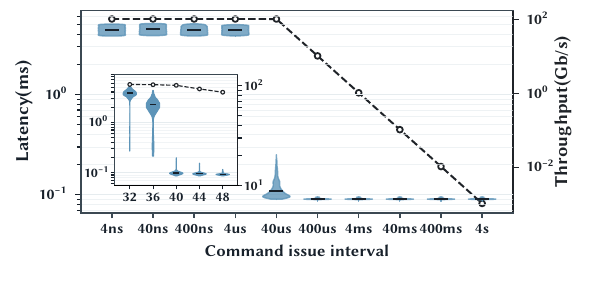}
    \end{center}
    \caption{\system{} NVMe read performance for 512\,KiB-sized reads for varying command issue intervals. The violin plots (blue) show the latency distribution, while the dotted line shows the average throughput (Gbps). Note the log scale for both. Shorter issue intervals cause queueing, while longer ones underutilize the NVMe path. The inset zooms into the $32$--$48$\,\textmu{}s range around the throughput knee, where queueing latency collapses while throughput remains near saturation.}
    \label{fig:nvme_read_interval}
\end{figure}

\subsection{NVMe Access Microbenchmarks}
\label{sec:nvme_microbenchmarks}

To evaluate the NVMe access datapath independently of the application workloads, we compare \system{} against the DPDK baseline (\S\ref{sec:host_baseline}) given exactly the same configuration.
We let \system{} directly generate NVMe commands with configurable transfer sizes and command issue intervals.
We vary these parameters and measure the read/write latency and throughput of both designs.

\vspace{5pt}
\noindent\textbf{\system{} at the PCIe bandwidth limit of Alveo U55C.}
We first characterize the SmartNIC-driven NVMe reads with a 512\,KiB command size, the maximum transfer size our SSD supports.
For each read, we measure the latency from NVMe command submission at the SmartNIC until the final beat of the read payload is received by the SmartNIC, and report the payload throughput.
Recall that the Alveo U55C connects through PCIe Gen3$\times16$, which provides a theoretical one-way bandwidth of 126\,Gbps before PCIe protocol overhead and is the main rate bottleneck in our prototype.

In Fig.~\ref{fig:nvme_read_interval}, we vary the interval between consecutive NVMe command submissions while keeping the outstanding command limit fixed.
The figure shows that with a fully utilized NVMe path, i.e., for command intervals of 40\,$\mu$s, \system{} sustains 100\,Gbps with an average read latency of $\sim$100\,$\mu$s.
Issuing commands at shorter intervals does not further increase throughput but increases latency to several milliseconds as outstanding NVMe commands accumulate.
Large command intervals underutilize the NVMe path.

\noindent\textbf{DPDK Host-side packetization limits large NVMe reads.}
Next, we compare \system{} with the DPDK baseline for varying NVMe read sizes.
The SSD in our testbed uses a 4\,KiB logical block size, which sets the minimum read size in this experiment.
It further supports transfers of up to 512\,KiB per NVMe command, i.e., 128 logical blocks.

Unlike \system{}, which moves data between the SmartNIC and NVMe storage through DMA, the DPDK baseline operates on a packet-oriented host path.
This path operates at a maximum of 8\,KiB of payload per packet such that larger NVMe transfers must be fragmented and assembled in network packets in the DPDK path. 
In contrast, \system{} can operate directly at larger NVMe/DMA transfer sizes.

\begin{figure}[t]
    \includegraphics[width=\linewidth]{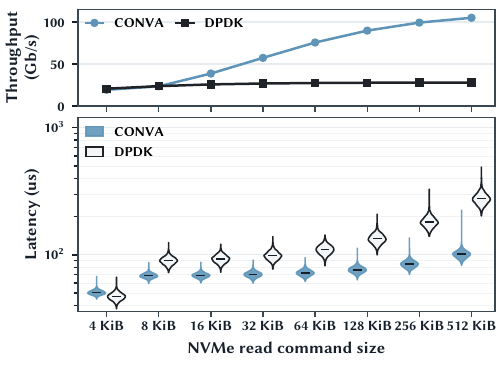}
    \caption{NVMe read performance across command sizes. The top panel reports read throughput, while the bottom panel shows the read latency distribution on a log scale. Both \system{} and DPDK issue one NVMe read per operation, but DPDK packetizes results larger than 8\,KiB. At 512\,KiB, \system{} reaches 105\,Gbps and reduces average read latency by 63.5\,\% compared to DPDK.}
    \label{fig:nvme_read_size}
\end{figure}

Fig.~\ref{fig:nvme_read_size} shows violin plots for the read latency along with the corresponding maximum throughput, i.e., we find the largest command issue interval that maximizes throughput without building up a persistent command queue.  
The figure shows that \system{} and DPDK perform similarly for small NVMe reads.
At 4\,KiB, DPDK achieves 20.7\,Gbps compared with 19.4\,Gbps for
\system{}, and at 8\,KiB, both sustain approximately 24\,Gbps.
At these read sizes, the fixed cost of issuing and completing an NVMe command dominates the small data transfer, limiting the benefit of direct SmartNIC control.
As the read size increases, \system{} benefits from the larger NVMe/DMA
transfer granularity and reaches 105\,Gbps at 512\,KiB.
In contrast, DPDK reaches approximately 28\,Gbps as the
returned payload is fragmented into packets and reassembled on the host-mediated transmit path.
At 512\,KiB, \system{} provides $3.75\times$ higher throughput
and reduces average read latency by 63.5\,\% compared to the DPDK baseline.

\begin{figure}[t]
    \includegraphics[width=\linewidth]{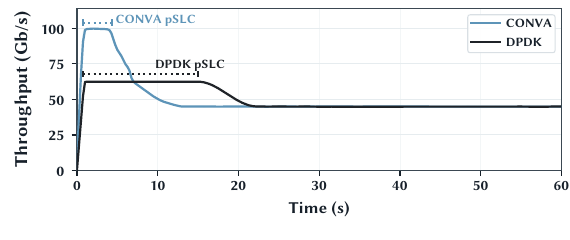}
    \caption{Write throughput for persistent 512\,KiB NVMe writes. \system{} reaches a substantially higher burst throughput, while DPDK fills the pSLC cache more slowly due to its lower write rate.}
    \label{fig:nvme_write_slc}
\end{figure}

\noindent\textbf{SSD pSLC caching affects NVMe write throughput.}
We next characterize the SmartNIC-driven NVMe writes.
Fig.~\ref{fig:nvme_write_slc} shows the throughput of continuous
512\,KiB NVMe writes over 60\,s.
\system{} initially reaches 100\,Gbps, but the throughput gradually decreases and stabilizes at 45\,Gbps.
We find that this behavior is caused by the SSD's pseudo Single Level Cell (pSLC) cache, where part of the TLC NAND (Triple-Level-Cell) is temporarily operated in an SLC-like mode to absorb writes at a higher rate.
Once this fast write region fills, the SSD transitions toward its native
sustained write rate.
Thus, the initial 100\,Gbps reflects the SSD's burst capability, whereas the approximately 45\,Gbps post-pSLC rate represents the sustained write bandwidth available to persistent maximum-rate workloads.

\begin{figure}[t]
    \includegraphics[width=\linewidth]{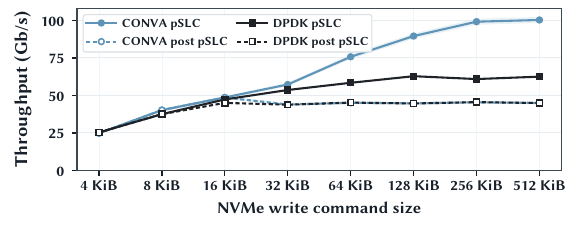}
    \caption{NVMe write throughput across command sizes. DPDK improves with larger writes but plateaus near 60--63\,Gbps, while \system{} continues to scale to approximately 100\,Gbps during the pSLC phase. After pSLC exhaustion, both designs converge toward the SSD's sustained write limit for larger commands.}
    \label{fig:nvme_write_size}
\end{figure}

\noindent\textbf{Write size strengthens the advantage of \system{}.}
We next vary the NVMe write size from 4\,KiB to 512\,KiB.
We keep the NVMe command size identical across the two designs, i.e., given the configured NVMe granularity for \system{}, the SmartNIC transfers the full write payload to the SSD via DMA, while the DPDK baseline collects the incoming data in 8\,KiB packets before submitting one NVMe command.
Fig.~\ref{fig:nvme_write_size} shows that both designs benefit from larger NVMe writes, but their pSLC performance diverges as the command size grows.
For small writes, the command processing overhead limits throughput, and the pSLC cache provides no benefit.
DPDK write throughput increases from 25.3\,Gbps at 4\,KiB to approximately 63\,Gbps for commands of 128\,KiB and larger.
In comparison, \system{} continues to scale to $\sim$102\,Gbps at 512\,KiB, providing about $1.6\times$ higher pSLC write throughput than DPDK.
Once the pSLC cache is exhausted, both designs converge to approximately $\sim$46\,Gbps for large command sizes, showing that the SSD becomes the bottleneck regardless of the higher front-end throughput.
The pSLC phase shows that when SSD write bandwidth is no longer the bottleneck, DPDK saturates earlier than \system{}.
A faster sustained-write SSD would therefore expose the host-side DPDK bottleneck and preserve more of \system{}'s front-end throughput advantage.

Note that DPDK achieves significantly higher throughput for writes than for reads.
This is because, for reads, it packetizes and returns the entire payload to the SmartNIC, while for writes it combines the received packets into one larger SPDK write and returns only the completion.
The higher write throughput is therefore due to lower host-side packet
processing, not faster SSD performance.

\noindent\textit{All experiments below use 512\,KiB NVMe accesses. }


\subsection{Concurrent access for 3D live streaming}
\label{sec:3dgs-eval}
Our first workload is 3D video streaming, in which a 3DGS video source stores a live stream at a \system{}-based edge while viewers \textit{simultaneously} request individual copies of that stream from that edge system. 

\noindent\textbf{Mapping 3DGS streaming to \system{} objects.}
The volumetric (3DGS) stream consists of frames usually created and played out at 30\,fps. 
We treat each 3DGS frame as one logical \system{} object. 
Following the layered representation in~\cite{lapisgs},
a frame contains one base layer and several enhancement layers that progressively improve quality.
For each frame, application nodes (clients) request the $k$th quality layer $L_k$ based on their connection bandwidth estimate.
We consider raw frames, where a frame has layers $L_0$--$L_3$ (in order of quality) that are roughly 17, 30, 59, and 137\,MiB, respectively.
The object directory exploits the sequential frame access pattern using a hot-object cache that maps recently accessed frames and manages an HBM cache containing the $50$ most recent complete frames, while storing all frames on the SSD. 
This makes use of the temporal locality of live streaming and allows requests for recent frames to avoid contention with SSD writes.

\noindent\textbf{3DGS Edge Streaming Scenarios.}
We consider two complementary streaming scenarios, i.e., first, we request frames, emulating a number of different clients, such that requests fall outside the HBM cache and the requested layer must be retrieved from NVMe storage.
Second, we evaluate a concurrent read/write live streaming scenario, where a stream producer writes frames to the NVMe while a number of clients request the stream. 
We use the second Alveo U55C as an emulator for the producer generating frame store requests and for client request generation at controlled rates.
For concurrent read/write live streaming, we denote the number of frames successfully persisted on SSD per second as \textit{store rate}, while \textit{store drop} is the fraction of offered frames that are not fully stored.
Thus, \textit{fetch rate} denotes the number of layer requests for which all response segments are transmitted to the clients.
\textit{CPU instructions/s} denotes the number of host-CPU instructions completed per second during steady-state execution and quantifies host-side processing overhead.
Unless stated otherwise, \system{} and DPDK/SPDK use 512\,KiB
NVMe accesses, a 64-entry outstanding-request window, and the same
maximum number of outstanding NVMe commands.

\noindent\textbf{\system{} accelerates NVMe-based 3D layer retrieval.}
To isolate \system{}'s NVMe read path, we stream $10^3$ requests for the layers that are not in the HBM cache.
Tab.~\ref{tab:3dgs_layer_fetch_512k_q64_latency_tput_cpu_instr} shows that
\system{} serves all four layers with essentially no steady-state host
processing. Using \texttt{perf}, we observe that \system{} uses less than 0.01 CPU cores (which stems from initialization) compared with 2.75--3.05
cores for DPDK\footnote{The arrows indicate the preferred metric direction:
$\uparrow$ denotes higher is better, while $\downarrow$ denotes lower is better.}.
For $L_3$, \system{} provides approximately $4\times$ higher streaming throughput
(103.5 vs. 25.95\,Gbps) while reducing the average fetch latency by approx. 75\,\% (44.5 to 11.2\,ms).

\begin{table}[t]
\centering
\caption{
Raw 3DGS streaming performance.
\system{} significantly reduces the latency and improves throughput relative to DPDK while eliminating host processing.
}
\label{tab:3dgs_layer_fetch_512k_q64_latency_tput_cpu_instr}

{
\setlength{\tabcolsep}{2.0pt}
\renewcommand{\arraystretch}{1.00}

\resizebox{\columnwidth}{!}{%
\begin{tabular}{|c|c|c|c|c|c|c|c|}
\hline

\multirow{2}{*}{\textbf{Layer}} &
\multicolumn{3}{c|}{\textbf{Latency (ms) $\downarrow$}} &
\multicolumn{3}{c|}{\textbf{Throughput (Gbps) $\uparrow$}} &
\multirow{2}{*}{\shortstack{\textbf{DPDK}\\[-1pt]
                             \textbf{CPU cores $\downarrow$}}} \\

\cline{2-7}

&
\rule{0pt}{3.0ex}\textbf{\system{}} &
\textbf{DPDK} &
\textbf{Reduction} &
\textbf{\system{}} &
\textbf{DPDK} &
\textbf{Gain} &
\\

\hline

$L_0$ & 1.70  & 6.02  & 71.8\% & 83.89  & 23.69 & 3.54$\times$ & 2.75 \\
$L_1$ & 2.86  & 10.30 & 72.2\% & 88.87  & 24.68 & 3.60$\times$ & 2.85 \\
$L_2$ & 5.46  & 19.75 & 72.4\% & 91.88  & 25.40 & 3.62$\times$ & 2.95 \\
$L_3$ & 11.17 & 44.55 & 74.9\% & 103.50 & 25.95 & 3.99$\times$ & 3.05 \\

\hline
\end{tabular}%
}
}
\end{table}










\vspace{6pt}
\noindent\textbf{\system{} sustains concurrent frame storage and retrieval.}
Next, we evaluate the end-to-end 3DGS edge streaming system under a live streaming scenario.
Specifically, a 3D video source writes the live stream into the \system{} edge system, and viewers concurrently request these recently generated frames as a stream.
We vary the source rate from 30 to 40\,fps while clients continuously request different quality layers of the frames.
For \system{}, all incoming raw frames are stored on the SSD, and stream requests that target the most recent frames are served from the HBM cache on the SmartNIC.
DPDK stores and fetches through its host-mediated SSD path.
We evaluate each quality layer $L_0$--$L_3$ separately.

\begin{table}[t]
\centering
\caption{Concurrent 3DGS store--fetch capacity where \system{} serves recent frames from HBM while storing the
complete stream on SSD. DPDK serves both operations through the
host-mediated SSD path.}
\label{tab:3dgs_service_capacity_512k}
\vspace{-1mm}
{\scriptsize
\setlength{\tabcolsep}{1.3pt}
\renewcommand{\arraystretch}{1.0}
\resizebox{\columnwidth}{!}{%
\begin{tabular}{|c|c|c|c|c|cccc|}
\hline
&
\multirow{3}{*}{\makecell{\textbf{Source rate}\\\textbf{(fps)}}} &
\multirow{3}{*}{\makecell{\textbf{Store rate $\uparrow$}\\\textbf{(fps)}}} &
\multirow{3}{*}{\makecell{\textbf{Drop $\downarrow$}\\\textbf{(\%)}}} &
\multirow{3}{*}{\makecell{\textbf{CPU $\downarrow$}\\\textbf{(inst./s)}\\\textbf{($10^9$)}}} &
\multicolumn{4}{c|}{\textbf{Fetch rate (fps) $\uparrow$}} \\
\cline{6-9}
& & & & &
\multirow{2}{*}{$\mathbf{L_0}$} &
\multirow{2}{*}{$\mathbf{L_1}$} &
\multirow{2}{*}{$\mathbf{L_2}$} &
\multirow{2}{*}{$\mathbf{L_3}$} \\
& & & & & & & & \\
\hline
\system{} & 30 & 30.0 & 0.0 & $<0.01$ & 425.2 & 268.9 & 144.1 & 69.1 \\
DPDK      & 30 & 30.0 & 0.0 & 59.6    & 58.3  & 34.1  & 17.8  & 7.9 \\
\hline
\system{} & 35 & 35.0 & 0.0 & $<0.01$ & 422.2 & 268.5 & 144.1 & 69.8 \\
DPDK      & 35 & 35.0 & 0.0 & 60.2    & 51.5  & 30.1  & 15.7  & 7.0 \\
\hline
\system{} & 40 & 39.5 & 1.3 & $<0.01$ & 419.4 & 264.6 & 142.5 & 68.4 \\
DPDK      & 40 & 37.0 & 7.5 & 60.8    & 46.2  & 27.0  & 14.1  & 6.2 \\
\hline
\end{tabular}%
}
}
\vspace{-2mm}
\end{table}

Tab.~\ref{tab:3dgs_service_capacity_512k} shows that \system{} maintains a high streaming fetch rate even as the source load increases, at essentially no CPU involvement.
At a 30\,fps store load, i.e., the minimum rate for \textit{smooth} playback, both systems store the entire incoming stream,
but \system{} still provides 69.1 $L_3$ fps, enough for more than
two concurrent raw streams\footnote{We measure raw streams with frame sizes given at the beginning of \S\ref{sec:3dgs-eval}. Compressed streams are not within the scope of this work. Note, however, that compressed 3DGS streams require $100\times$ less rate than raw streams~\cite{shi2026evogs}.}, whereas DPDK reaches only $7.9$\,fps, below the smooth playback (live) threshold.
As the source load increases to 40\,fps, \system{}'s store rate eventually saturates at the SSD write limit, while HBM-based fetching remains largely unaffected. 
DPDK starts dropping frames. 
\noindent\textbf{SmartNIC HBM isolates recent-frame retrieval from SSD contention.}
Next, we study the benefit of the HBM cache on the SmartNIC.
We fix the incoming frame-store rate from the stream source at 30\,fps and increase the number
of concurrent client retrieval streams, where each stream requests one layer at
30\,fps.
With the HBM cache enabled, \system{} serves recent frame requests from cache, while storing all incoming frames on SSD.
We then repeat the experiment with the HBM cache disabled, forcing all requests to NVMe storage.

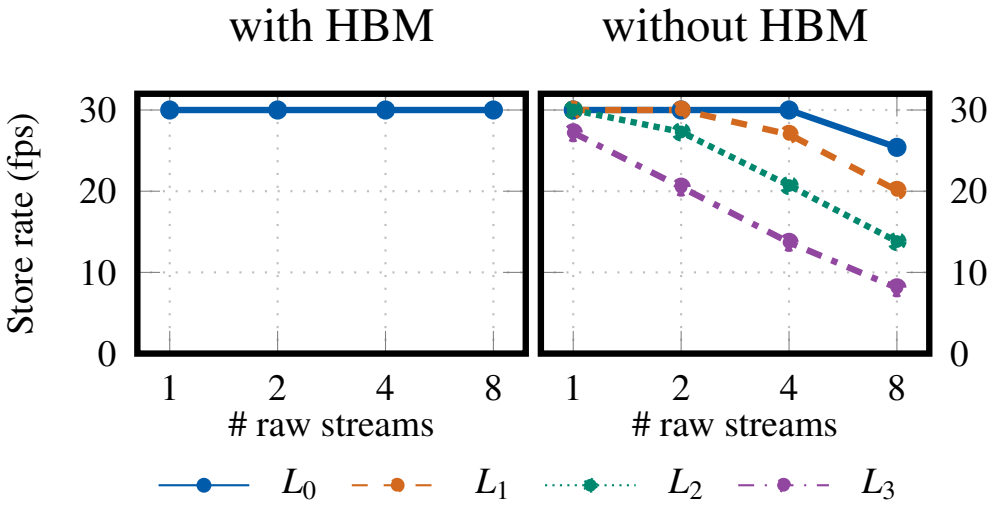
\begin{figure}[t]
\centering
\begin{tikzpicture}

\begin{axis}[
    name=L0,
    width=0.49\columnwidth,
    height=3.3cm,
    title={$L_0$},
    title style={
        font=\small,
        yshift=-3pt,
    },
    xlabel={\# raw streams},
    xlabel style={
        yshift=5pt,
    },
    ylabel={Fetch drop (\%)},
    symbolic x coords={1,2,4,8},
    xtick=data,
    ymin=-2,
    ymax=80,
    ytick={0,20,40,60,80},
    grid=major,
    grid style={dotted},
    tick label style={font=\scriptsize},
    label style={font=\scriptsize},
    line width=1.1pt,
    legend style={
        draw=none,
        font=\scriptsize,
        text=black,
        at={(0.03,0.97)},
        anchor=north west,
        row sep=-1pt,
    },
]
\addplot[
    color=hbmblue,
    solid,
    mark=*,
    mark size=1.2pt,
]
coordinates {(1,0) (2,0) (4,0) (8,0)};
\addlegendentry{HBM}

\addplot[
    color=nohbmred,
    dashed,
    mark=*,
    mark size=1.2pt,
]
coordinates {(1,0) (2,0) (4,0) (8,15.1)};
\addlegendentry{no HBM}
\end{axis}

\begin{axis}[
    name=L1,
    at={(L0.east)},
    anchor=west,
    xshift=0.10cm,
    width=0.49\columnwidth,
    height=3.3cm,
    title={$L_1$},
    title style={
        font=\small,
        yshift=-3pt,
    },
    xlabel={\# raw streams},
    xlabel style={
        yshift=5pt,
    },
    ylabel={},
    ylabel style={
        at={(axis description cs:1.22,0.5)},
        anchor=south,
        rotate=-90,
    },
    yticklabel pos=right,
    symbolic x coords={1,2,4,8},
    xtick=data,
    ymin=-2,
    ymax=80,
    ytick={0,20,40,60,80},
    grid=major,
    grid style={dotted},
    tick label style={font=\scriptsize},
    label style={font=\scriptsize},
    line width=1.1pt,
]
\addplot[
    color=hbmblue,
    solid,
    mark=*,
    mark size=1.2pt,
]
coordinates {(1,0) (2,0) (4,0) (8,0)};

\addplot[
    color=nohbmred,
    dashed,
    mark=*,
    mark size=1.2pt,
]
coordinates {(1,0) (2,0) (4,9.5) (8,32.2)};
\end{axis}

\begin{axis}[
    name=L2,
    at={(L0.south)},
    anchor=north,
    yshift=-1.35cm,
    width=0.49\columnwidth,
    height=3.3cm,
    title={$L_2$},
    title style={
        font=\small,
        yshift=-3pt,
    },
    xlabel={\# raw streams},
    xlabel style={
        yshift=5pt,
    },
    ylabel={Fetch drop (\%)},
    symbolic x coords={1,2,4,8},
    xtick=data,
    ymin=-2,
    ymax=80,
    ytick={0,20,40,60,80},
    grid=major,
    grid style={dotted},
    tick label style={font=\scriptsize},
    label style={font=\scriptsize},
    line width=1.1pt,
]
\addplot[
    color=hbmblue,
    solid,
    mark=*,
    mark size=1.2pt,
]
coordinates {(1,0) (2,0) (4,0) (8,40.0)};

\addplot[
    color=nohbmred,
    dashed,
    mark=*,
    mark size=1.2pt,
]
coordinates {(1,0) (2,8.3) (4,30.1) (8,53.4)};
\end{axis}

\begin{axis}[
    name=L3,
    at={(L1.south)},
    anchor=north,
    yshift=-1.35cm,
    width=0.49\columnwidth,
    height=3.3cm,
    title={$L_3$},
    title style={
        font=\small,
        yshift=-3pt,
    },
    xlabel={\# raw streams},
    xlabel style={
        yshift=5pt,
    },
    ylabel={},
    ylabel style={
        at={(axis description cs:1.22,0.5)},
        anchor=south,
        rotate=-90,
    },
    yticklabel pos=right,
    symbolic x coords={1,2,4,8},
    xtick=data,
    ymin=-2,
    ymax=80,
    ytick={0,20,40,60,80},
    grid=major,
    grid style={dotted},
    tick label style={font=\scriptsize},
    label style={font=\scriptsize},
    line width=1.1pt,
]
\addplot[
    color=hbmblue,
    solid,
    mark=*,
    mark size=1.2pt,
]
coordinates {(1,0) (2,0) (4,42.4) (8,71.2)};

\addplot[
    color=nohbmred,
    dashed,
    mark=*,
    mark size=1.2pt,
]
coordinates {(1,8.3) (2,31.2) (4,54.0) (8,72.8)};
\end{axis}

\node[
    anchor=north,
    font=\small
] (labelA) at ($(L2.south east)!0.5!(L3.south west)+(0,-0.70cm)$)
{(a) No fetch drops mean smooth playback for a quality layer.};

\begin{axis}[
    name=SHBM,
    at={(L2.south)},
    anchor=north,
    yshift=-2.15cm,
    width=0.49\columnwidth,
    height=3.3cm,
    title={with HBM},
    xlabel={\# raw streams},
    xlabel style={
        yshift=5pt,
    },
    ylabel={Store rate (fps)},
    symbolic x coords={1,2,4,8},
    xtick=data,
    ymin=0,
    ymax=32,
    ytick={0,10,20,30},
    grid=major,
    grid style={dotted},
    tick label style={font=\scriptsize},
    label style={font=\scriptsize},
    title style={font=\small},
    line width=1.2pt,
]
\addplot[
    color=hbmblue,
    solid,
    mark=*,
    mark size=1.2pt,
]
coordinates {(1,30) (2,30) (4,30) (8,30)};
\end{axis}

\begin{axis}[
    name=SNOHBM,
    at={(L3.south)},
    anchor=north,
    yshift=-2.15cm,
    width=0.49\columnwidth,
    height=3.3cm,
    title={without HBM},
    xlabel={\# raw streams},
    xlabel style={
        yshift=5pt,
    },
    ylabel={},
    ylabel style={
        at={(axis description cs:1.22,0.5)},
        anchor=south,
        rotate=-90,
    },
    yticklabel pos=right,
    symbolic x coords={1,2,4,8},
    xtick=data,
    ymin=0,
    ymax=32,
    ytick={0,10,20,30},
    grid=major,
    grid style={dotted},
    tick label style={font=\scriptsize},
    label style={font=\scriptsize},
    title style={font=\small},
    line width=1.2pt,
    legend to name=layerlegend,
    legend columns=4,
    legend style={
        draw=none,
        font=\scriptsize,
        text=black,
        column sep=4pt,
    },
]

\addplot[
    color=layerzero,
    solid,
    mark=*,
    mark size=1.2pt,
]
coordinates {(1,30.0) (2,30.0) (4,30.0) (8,25.4)};
\addlegendentry{$L_0$}

\addplot[
    color=layerone,
    dashed,
    mark=*,
    mark size=1.2pt,
]
coordinates {(1,30.0) (2,30.0) (4,27.0) (8,20.1)};
\addlegendentry{$L_1$}

\addplot[
    color=layertwo,
    densely dotted,
    mark=*,
    mark size=1.2pt,
]
coordinates {(1,30.0) (2,27.3) (4,20.7) (8,13.8)};
\addlegendentry{$L_2$}

\addplot[
    color=layerthree,
    dashdotted,
    mark=*,
    mark size=1.2pt,
]
coordinates {(1,27.2) (2,20.5) (4,13.7) (8,8.1)};
\addlegendentry{$L_3$}

\end{axis}

\node[
    anchor=north,
    text=black
] (layerlegendnode)
at ($(SHBM.south east)!0.5!(SNOHBM.south west)+(0,-0.5cm)$)
{\ref{layerlegend}};

\node[
    anchor=north,
    font=\small
] at ($(layerlegendnode.south)+(0,0.18cm)$)
{(b) Achieved store rate with and without HBM cache.};

\end{tikzpicture}

\vspace{-1mm}
\caption{
The SmartNIC HBM cache serves the raw live (30\,fps) client streams at a simultaneous live (30\,fps) store rate.
We increase the number of concurrent raw retrieval streams until fetch drops are detected, i.e., the fraction of missing frames in the client stream leading to playback stalling.
Note that 1 raw stream is equivalent to $\sim$100 coded client streams~\cite{shi2026evogs}.
}
\label{fig:3dgs_hbm_streams}
\vspace{-2mm}
\end{figure}

Fig.~\ref{fig:3dgs_hbm_streams} shows that the HBM cache preserves the live 30\,fps store rate as the streaming demand increases, while disabling the cache causes progressively larger store and fetch losses for higher quality layers.
This leads, first, to non-smooth playback on the client side, so-called stalling, as the \textit{fetched frame rate} is $<30$\,fps, and secondly, to an incomplete stored video as the \textit{store rate} is $<30$\,fps.

\subsection{Expert Retrieval for MoE-Inference}
\label{sec:colibri}
\noindent\textbf{Mapping MoE-Inference to \system{} objects.} Our second workload is a MoE inference system, i.e., Colibri~\cite{colibri} that \textit{keeps a subset of experts in memory and fetches missing experts from the SSD}.
Except for extending expert storage to a remote SSD at a \system{} worker and fetching these experts over the network, we make no modifications to Colibri.
We treat each expert payload as one logical \system{} object, identified by a layer ID $L_i$ and an expert ID $E_i$. During inference, the application node requests an expert $(L_i,E_i)$, where each remotely fetched expert is 20.25\,MiB.
We vary the application node RAM budget from 20 to 31\,GB, changing the fraction of experts served from local memory and, therefore, the number of remote expert fetches.
For each RAM budget, all configurations use the same prompt, generate 32 tokens, and use the same expert cache policy and expert-access sequence.
The corresponding cache-hit rates are 2.4\,\%, 8.1\,\%, 23.1\,\%, and 35.9\,\% for 20, 24, 28, and 31\,GB, respectively.

\noindent\textbf{\system{} accelerates end-to-end MoE inference.}
Tab.~\ref{tab:colibri_512k} shows that \system{} improves expert retrieval in Colibri.
Smaller RAM on the application node leads to more experts being offloaded. 
Across the evaluated application node RAM budgets, \system{} reduces the average per-expert SSD
retrieval time from $\sim$6.5\,ms to at most 2.00\,ms.
We define wall time as the elapsed time on the application node from prompt submission until the inference response completes.
It includes both prefill and decode, which combine expert-fetch delays with model computation and other runtime overheads.
Since \system{} accelerates only expert fetching, its improvement in end-to-end wall time is smaller than the reduction in per-expert retrieval latency.
Nevertheless, \system{} reduces the overall inference wall time by up to 26\,\%.

\begin{table}[t]
\centering
\caption{
End-to-end MoE inference performance for different application node memory sizes. Less RAM offloads more experts to \system{} and increases remote expert loads. \system{} substantially reduces per-expert read latency and end-to-end wall times with no host-side instruction overhead.
}
\label{tab:colibri_512k}
{\footnotesize
\setlength{\tabcolsep}{1.5pt}
\renewcommand{\arraystretch}{1.05}
\begin{tabular}{|c|c|c|c|c|c|}
\hline
\multirow{2}{*}{\makecell{\textbf{RAM}\\\textbf{(GB)}}} &
\multirow{2}{*}{\makecell{\textbf{\# expert}\\\textbf{loads}}} &
\multirow{2}{*}{\textbf{Baseline}} &
\multirow{2}{*}{\makecell{\textbf{Read lat./}\\\textbf{expert (ms) $\downarrow$}}} &
\multirow{2}{*}{\makecell{\textbf{Wall time}\\\textbf{(s) $\downarrow$}}} &
\multirow{2}{*}{\makecell{\textbf{CPU instr./}\\\textbf{fetch ($10^9$) $\downarrow$}}} \\
& & & & & \\
\hline

\multirow{2}{*}{20} & \multirow{2}{*}{24,454} & DPDK
& 6.38 & 972 & 9.37 \\
& & \system{}
& 1.82 & 750 & $<0.001$ \\
\hline

\multirow{2}{*}{24} & \multirow{2}{*}{23,391} & DPDK
& 6.44 & 947 & 8.88 \\
& & \system{}
& 1.89 & 705 & $<0.001$ \\
\hline

\multirow{2}{*}{28} & \multirow{2}{*}{20,607} & DPDK
& 6.49 & 863 & 8.37 \\
& & \system{}
& 1.94 & 745 & $<0.001$ \\
\hline

\multirow{2}{*}{31} & \multirow{2}{*}{18,220} & DPDK
& 6.56 & 792 & 8.59 \\
& & \system{}
& 2.00 & 636 & $<0.001$ \\
\hline

\end{tabular}
}
\end{table}

\noindent\textbf{\system{} hides expert placement with low overhead.}
We evaluate placement-transparent access across \system{} workers.
We use our prototype to emulate two workers by partitioning the SSD into two disjoint regions
with independent object directories on the SmartNIC.
The application node issues 1000 expert requests while we vary the fraction initially sent to a \textit{non-owner} \system{} from 0 to 100\,\%.
On a remote lookup, the non-owner resolves the worker owning the expert and forwards the request through the network switch.
We emulate the inter-worker network path delay by an additional 100\,$\mu$s before the request enters the second worker.
The \textit{owner} retrieves the expert from the SSD and responds directly to the application node.
We measure the retrieval rate at the Tofino ingress on the worker-side link, before the response reaches the application node, and count an expert as retrieved once all its response segments arrive at the switch.
Tab.~\ref{tab:colibri_worker_routing} shows that \system{} successfully hides the expert placement from the application node.
The expert retrieval rate remains essentially stable and agnostic to the fraction of requests redirected. 


\begin{table}[t]
\centering
\caption{
Impact of redirection across two emulated
\system{} workers.
Experts are partitioned across two SSD regions, and redirected requests are switched over the network after resolving the expert owner.
Each configuration comprises $10^3$ expert fetches.
}
\label{tab:colibri_worker_routing}
{\small
\renewcommand{\arraystretch}{1.08}
\resizebox{\columnwidth}{!}{%
\begin{tabular}{|c|c|c|c|c|c|}
\hline
\textbf{\% of requests redirected} & 0 & 25 & 50 & 75 & 100 \\
\hline
\makecell{\textbf{Retrieval rate}\\\textbf{(experts/s) $\uparrow$}}
& 524.9 & 518.1 & 511.4 & 505.0 & 498.7 \\
\hline
\end{tabular}%
}
}
\end{table}

\noindent\textbf{\system{} paces responses to prevent application-side congestion.}
Finally, we evaluate \system{}'s transmission-control mechanism when the worker can serve experts faster than the application node can receive them.
In this experiment, the application node hardware is connected via a 10\,Gbps link, while \system{} retrieves experts at approximately 100\,Gbps.
Without pacing, this rate mismatch can fill the application-side egress queue and lead to packet loss.

We issue $1000$ Colibri expert requests from the application node and compare the default request-level token-bucket pacing with a configuration in which completed response segments are transmitted immediately.
We allow at most $W$ expert requests to be active at the same time.
For each request, the application node specifies a maximum response rate of $10/W$\,Gbps, so the aggregate requested response rate stays within its 10\,Gbps receive rate.
We first set $W=64$, matching the 64-entry Request Context Table in our prototype, and issue requests until the window is full, then issue a new request whenever \system{} finishes transmitting an active response.

We measure packet loss at the application node and count an expert as complete only when the application node has received all its response segments.
We additionally record the application-side Tofino egress-queue
occupancy to observe the queue buildup of response traffic in the network.
At $W=64$, disabling pacing fills the egress queue to 20\,MiB and drops 88.9\,\% of response packets, leaving no complete expert transfers, whereas transmission control limits the peak queue occupancy to 0.25\,MiB, eliminates packet loss, and sustains an expert delivery rate of $56.4$ experts/s at 9.59\,Gbps of goodput.
Without pacing, the faster worker response path fills the application-side queue and drops response packets, resulting in incomplete expert transfers.
With pacing, \system{} limits the aggregate response rate to the application node's receive capacity, preventing packet loss and preserving complete-expert goodput.
We additionally vary the outstanding-request window from
$W=1$ to $64$ and observe the same behavior.

\section{Discussion and Related Work}
\label{sec:discussion}

We designed \system{} to bypass the host CPU entirely, using only parts of the host's address space for bounce buffers and the control interface to transfer data to storage.
The SmartNIC redirects unfulfillable requests directly without host intervention.
Below we discuss related work in this design space.

\noindent\textbf{Kernel-Bypass Techniques.}
Traditional kernel-bypass techniques eliminate OS involvement from critical I/O paths, which reduces latency and improves determinism.
Several works proposed removing the kernel from the data plane to reduce networking overhead, either via user-space constructs~\cite{peter2015arrakis,belay2016ix,yasukata2016stackmap} or accelerators~\cite{ni2019advancing,bluefield3-ds}.
Some approaches go further by giving user-space applications complete control over network~\cite{dpdk_pmd} or storage~\cite{spdk_nvme, yadalam2024bypassd} devices.
This increased access lets applications trade complexity for performance gains through workload-specific optimizations. 

However, when the workload runs not on the host CPU, but on external accelerators, such as GPGPUs or SmartNICs, traditional kernel bypass still incurs a large overhead. We show this with our baseline application: even when bypassing the kernel, a software process is still needed to forward requests between storage and the NIC.
\textit{We observe that true kernel bypass for accelerator-based workloads requires bypassing the host CPU entirely}.

GPUDirect~\cite{nvidia_gpudirect_rdma} and NVMMU~\cite{zhang2015nvmmu} provide building blocks for bypassing the host during storage transfers.
BaM~\cite{qureshi2023gpu} gives GPU threads fine-grained storage access through GPU-based queues, I/O buffers, and a software cache.
Further, a GPU-optimized filesystem implementation was proposed in~\cite{maucher2024full}.
However, these works focus on \emph{host-local} storage, while \system{} exposes SSDs on SmartNIC-equipped storage nodes to remote applications.

We argue that modern GPGPUs are essentially hosts within the host, with dedicated memory, an MMU, management cores, accelerators, and an OS.
They build their own abstraction layers before exposing resources to applications, forgoing the workload-tailored access that kernel-bypass techniques aim to enable.
\system{}, in contrast, lets remote applications communicate directly with local storage in hardware.

\noindent\textbf{Accessing Remote Memory.}
A crucial building block enabling host-bypass for external devices is the ability to access memory independently of the host CPU.
PCIe peer-to-peer DMA (P2PDMA) lets PCIe endpoints directly access other endpoints' device-local memory.
For example, GPUDirect~\cite{nvidia_gpudirect_rdma} uses this to provide a direct data path between GPUs and NVMe devices.
While P2PDMA would remove the need for a host-side bounce buffer in the FPGA-SSD pipeline, we did not use it in \system{} because of limited on-device memory.
For our SmartNIC, this amounts to 16\,GiB, which is needed in part for bookkeeping, while the host's main memory is relatively abundant, making it useful as a cache if required.

Remote DMA (RDMA) provides access to remote memory over a network~\cite{infiniband_spec, rocev2_spec}.
However, an application must translate memory operations into RDMA \textit{verbs}, which is not straightforward.
CXL.mem~\cite{li2023pond, cxl3spec} partially solves this by allowing remote storage pools to be accessed as regular byte-granular memory.
These protocols provide only memory access, leaving synchronization and access semantics to the application layer.
\system{} separates the access from the object-level semantics. 
Remote application nodes need not work at storage granularity,  instead, they use \textit{application-specific} object manipulation and streaming protocols, which the \system{} worker maps to local NVMe access. 

\noindent\textbf{Accessing Remote Block Storage.}
Providing access to remote storage via a network link is a well-established technique.
Protocols such as iSCSI~\cite{satran2004iscsi} or Fiber Channel~\cite{fibrechannel1994} were introduced over 20 years ago.
NVMe over Fabrics (NVMe-oF)~\cite{nvmeof-1-1a} enables remote NVMe access through transports such as RDMA~\cite{nvme_spec_rdma} and TCP (NVMe/TCP)~\cite{nvme_spec_tcp}.
While these techniques disaggregate the file system from the (remote) block-device location, 
in \system{} the SmartNIC translates incoming object requests into local NVMe operations. 
This separation enables the SmartNIC to maintain state and \textit{multiplex access} to the SSD across different application endpoints. 
As a result, multiple application endpoints can share the same SSD-backed worker without issuing or coordinating NVMe commands themselves. 




\noindent\textbf{Accelerating Volumetric Streaming.}
Prior work has reduced the cost of volumetric streaming through accelerated processing and caching.
GROOT~\cite{lee2020groot} restructures volumetric point-cloud data to
enable parallel decoding and reduce both transmission and decoding costs.
YuZu~\cite{zhang2022yuzu} accelerates 3D super-resolution and integrates
it into a line-rate adaptive volumetric streaming system.
More recently, Super-VV~\cite{ganji2026super} accelerates live volumetric
encoding and decoding through tile-parallel and in-memory optimizations.
Other systems such as 
CaV3~\cite{liu2023cav3} exploit caching to reduce repeated data movement. Specifically, it caches volumetric tiles that are likely to
reappear in the viewer's future viewport, reducing redundant content transmission.
These approaches optimize computation, representation, or caching in the
volumetric streaming pipeline.
In contrast, \system{} addresses a complementary storage-side bottleneck as it keeps
recent frame data close to the network and moves object lookup and NVMe
access to the SmartNIC. This allows frame retrieval to proceed concurrently
with storage of the incoming volumetric stream.

\noindent\textbf{Accelerating Inference through Caching and Data Movement.}
Large-model inference increasingly relies on moving model state between
GPU memory, host memory, remote nodes, and storage.
For MoE models, systems such as
MoE-Infinity~\cite{xue2024moeinfinity} exploit expert-access patterns for
caching and prefetching, while Fiddler~\cite{kamahori2025fiddler} and
MoE-Lightning~\cite{cao2025moelightning} accelerate inference by moving activations instead of experts or paging experts, respectively. 

A related challenge appears in LLM inference, where large KV
caches are reused and transferred between serving nodes.
CacheGen~\cite{liu2024cachegen} compresses and streams KV caches over the
network to reduce context-loading latency.
Mooncake~\cite{qin2025mooncake} instead builds a disaggregated KV-cache pool spanning CPU memory, SSDs, and network resources and schedules cache placement and transfer across inference nodes.
Beluga~\cite{yang2026beluga} uses CXL to provide GPUs with access to a shared memory pool for KV cache storage and to avoid RDMA-based disaggregated memory. 
Recent work also explores eliminating CPU intervention from SSD-backed
KV-cache access~\cite{qiu2026tutti}.

These systems demonstrate that moving or caching large inference objects, i.e., experts or KV caches, can become a performance bottleneck once the model size exceeds
the GPU memory.
\system{} targets the underlying remote fetching mechanisms. First, it accelerates reading experts from remote SSDs and entirely bypasses the CPU.
Second, it multiplexes the access from multiple application nodes to many experts distributed over different SSDs. The inference application node need not manage expert storage or access semantics.

\section{Conclusion}
\label{sec:conclusion}

We presented \system{}, a system for fine-grained remote access to SSD objects that co-locates NVMe access and network processing on a SmartNIC, bypassing the host CPU entirely. 
The key to this design is enabling the SmartNIC to directly control the SSD through an IOMMU-protected shared I/O address space that provides the required NVMe queues, segment buffers, and controller MMIO registers while isolating the rest of host memory.
Further, \system{} separates object-level request processing from the mechanisms to access and control the SSD. 
Its network logic composes direct-access storage nodes into a distributed NVMe system. 

Our evaluation with two diverse applications, namely 3D video streaming and Mixture-of-Experts inference, both of which stream objects remotely from SSDs, shows that this design reduces the latency of accessing subsets of SSD objects by up to $75\%$ and significantly improves throughput over DPDK/SPDK by up to $3.9 \times$.
The results show that placing object-level processing next to NVMe access on the SmartNIC enables remote object requests to be scheduled and optimized close to the SSD, while retaining a common abstraction across storage nodes.
More broadly, \system{} shows that SmartNICs can provide an object-aware data plane for composable NVMe storage, allowing remote applications to access distributed SSD-stored objects without host-side I/O orchestration or explicit placement management.





\bibliographystyle{plain}
\bibliography{reference}

@inproceedings{qureshi2023gpu,
  title={{GPU-initiated on-demand high-throughput storage access in the BAM system architecture}},
  author={Qureshi, Zaid and Mailthody, Vikram Sharma and Gelado, Isaac and Min, Seungwon and Masood, Amna and Park, Jeongmin and Xiong, Jinjun and Newburn, Chris J and Vainbrand, Dmitri and Chung, I-Hsin and others},
  booktitle={Proceedings of the 28th ACM International Conference on Architectural Support for Programming Languages and Operating Systems, Volume 2},
  pages={325--339},
  year={2023}
}

@misc{bluefield3-ds,
  title        = {{NVIDIA BlueField-3 DPU Datasheet}},
  author       = {{NVIDIA}},
  year         = {2021},
  howpublished = {Datasheet,
  \url{https://www.nvidia.com/content/dam/en-zz/Solutions/Data-Center/documents/datasheet-nvidia-bluefield-3-dpu.pdf}}
}

@inproceedings{panic-osdi20,
  title     = {{{PANIC}: A High-Performance Programmable {NIC} for Multi-tenant Networks}},
  author    = {Lin, Jiaxin and Patel, Kiran and Stephens, Brent E. and Sivaraman, Anirudh and Akella, Aditya},
  booktitle = {Proceedings of the 14th USENIX Symposium on Operating Systems Design and Implementation (OSDI)},
  year      = {2020},
  url       = {https://www.usenix.org/system/files/osdi20-lin.pdf}
}

@misc{nvmeof-1-1a,
  author       = {{NVM Express, Inc.}},
  title        = {{NVM Express over Fabrics, Revision 1.1a}},
  year         = {2021},
  howpublished = {\url{https://nvmexpress.org/wp-content/uploads/NVMe-over-Fabrics-1.1a-2021.07.12-Ratified.pdf}}
}

@article{kerbl2023_3dgs,
  author  = {Kerbl, Bernhard and Kopanas, Georgios and Leimk{\"u}hler, Thomas and Drettakis, George},
  title   = {{3D Gaussian Splatting for Real-Time Radiance Field Rendering}},
  journal = {ACM Transactions on Graphics},
  volume  = {42},
  number  = {4},
  year    = {2023},
  doi     = {10.1145/3592433}
}

@inproceedings{lepikhin2021_gshard,
  author    = {Lepikhin, Dmitry and Lee, HyoukJoong and Xu, Yuanzhong and Chen, Dehao and Firat, Orhan and Huang, Yanping and Krikun, Maxim and Shazeer, Noam and Chen, Zhifeng},
  title     = {{{GShard}: Scaling Giant Models with Conditional Computation and Automatic Sharding}},
  booktitle = {International Conference on Learning Representations},
  year      = {2021}
}

@article{fedus2022_switch,
  author  = {Fedus, William and Zoph, Barret and Shazeer, Noam},
  title   = {{Switch Transformers: Scaling to Trillion Parameter Models with Simple and Efficient Sparsity}},
  journal = {Journal of Machine Learning Research},
  volume  = {23},
  number  = {120},
  pages   = {1--39},
  year    = {2022}
}

@inproceedings{rajbhandari2022_deepspeed_moe,
  author    = {Rajbhandari, Samyam and Li, Conglong and Yao, Zhewei and Zhang, Minjia and Yazdani Aminabadi, Reza and Awan, Ammar Ahmad and Rasley, Jeff and He, Yuxiong},
  title     = {{{DeepSpeed-MoE}: Advancing Mixture-of-Experts Inference and Training to Power Next-Generation AI Scale}},
  booktitle = {Proceedings of the 39th International Conference on Machine Learning},
  series    = {Proceedings of Machine Learning Research},
  volume    = {162},
  pages     = {18332--18346},
  year      = {2022}
}

@misc{colibri,
  title  = {{Colibri: {Pure-C MoE} Runtime with Disk-Resident Expert Streaming}},
  year   = {2026},
  author       = {Vincenzo Fornaro},
  howpublished = {\url{https://github.com/JustVugg/colibri}},
  year         = {2026},
  note         = {GitHub repository}
}

@inproceedings{liu2019_ipipe,
  author    = {Liu, Ming and Cui, Tianyi and Schuh, Henry and Krishnamurthy, Arvind and Peter, Simon and Gupta, Karan},
  title     = {{Offloading Distributed Applications onto SmartNICs using iPipe}},
  booktitle = {Proceedings of ACM SIGCOMM},
  year      = {2019},
  doi       = {10.1145/3341302.3342079}
}

@inproceedings{phothilimthana2018_floem,
  author    = {Phothilimthana, Phitchaya Mangpo and Liu, Ming and Kaufmann, Antoine and Peter, Simon and Bodik, Rastislav},
  title     = {{Floem: A Programming System for NIC-Accelerated Network Applications}},
  booktitle = {Proceedings of OSDI},
  year      = {2018}
}

@misc{dpdk_pmd,
  author       = {{DPDK Project}},
  title        = {{Poll Mode Driver}},
  howpublished = {Data Plane Development Kit 26.07.0 Programmer's Guide,
                  \url{https://doc.dpdk.org/guides/prog_guide/ethdev/ethdev.html}},
  note         = {Accessed: 2026-09-15}
}

@misc{spdk_nvme,
  author = {{SPDK Project}},
  title  = {{What is SPDK?}},
  note   = {SPDK documentation}
}

@misc{spdk_nvme_submit,
  author = {{SPDK Project}},
  title  = {{Submitting I/O to an NVMe Device}},
  year   = {2026},
  note   = {SPDK NVMe documentation}
}

@misc{nvme_spec,
  author = {{NVM Express, Inc.}},
  title  = {{NVM Express Base Specification, Revision 2.3}},
  note   = {Ratified August 1, 2025}
}

@misc{nvme_spec_rdma,
  author = {{NVM Express, Inc.}},
  title  = {{NVM Express NVMe over RDMA Transport Specification, Revision 1.2}},
  note   = {Ratified August 1, 2025}
}

@misc{nvme_spec_tcp,
  author = {{NVM Express, Inc.}},
  title  = {{NVM Express NVMe over TCP Transport Specification, Revision 1.2}},
  note   = {Ratified August 1, 2025}
}

@inproceedings{maucher2024full,
  title={{Full-Scale File System Acceleration on GPU}},
  author={Maucher, Peter and Kittner, Lennard and Rath, Nico and Lucka, Gregor and Werling, Lukas and Khalil, Yussuf and Gr{\"o}ninger, Thorsten and Bellosa, Frank},
  booktitle={Tagungsband des FG-BS Fr{\"u}hjahrstreffens 2024},
  organization={Gesellschaft f{\"u}r Informatik eV}
}

@article{peter2015arrakis,
  title={{Arrakis: The operating system is the control plane}},
  author={Peter, Simon and Li, Jialin and Zhang, Irene and Ports, Dan R.K. and Woos, Doug and Krishnamurthy, Arvind and Anderson, Thomas and Roscoe, Timothy},
  journal={ACM Transactions on Computer Systems (TOCS)},
  volume={33},
  number={4},
  pages={1--30},
  year={2015},
  publisher={ACM New York, NY, USA}
}

@inproceedings{zhang2015nvmmu,
  title={{Nvmmu: A non-volatile memory management unit for heterogeneous GPU-SSD architectures}},
  author={Zhang, Jie and Donofrio, David and Shalf, John and Kandemir, Mahmut T and Jung, Myoungsoo},
  booktitle={2015 International Conference on Parallel Architecture and Compilation (PACT)},
  pages={13--24},
  organization={IEEE}
}

@inproceedings{yadalam2024bypassd,
  title={{BypassD: Enabling fast userspace access to shared SSDs}},
  author={Yadalam, Sujay and Alverti, Chloe and Karakostas, Vasileios and Gandhi, Jayneel and Swift, Michael},
  booktitle={Proceedings of the 29th ACM International Conference on Architectural Support for Programming Languages and Operating Systems, Volume 1},
  pages={35--51},
  year={2024}
}

@article{yang2026beluga,
  title={{Beluga: A CXL-based memory architecture for scalable and efficient LLM KV cache management}},
  author={Yang, Xinjun and Hu, Qingda and Li, Junru and Li, Feifei and Zhu, Yicong and Zhou, Yuqi and Lin, Qiuru and Dai, Jian and Kong, Yang and Zhang, Jiayu and others},
  journal={Proceedings of the ACM on Management of Data},
  volume={4},
  number={1,(SIGMOD},
  pages={1--29},
  year={2026},
  publisher={ACM New York, NY, USA}
}

@inproceedings{lee2020groot,
  title={{GROOT: A real-time streaming system of high-fidelity volumetric videos}},
  author={Lee, Kyungjin and Yi, Juheon and Lee, Youngki and Choi, Sunghyun and Kim, Young Min},
  booktitle={Proceedings of the 26th Annual International Conference on Mobile Computing and Networking},
  pages={1--14},
  year={2020}
}

@inproceedings{ganji2026super,
  title={{Super-Resolution Meets Compression in Live VV: Light on Bits, Rich on Quality}},
  author={Ganji, Sepehr and Allahveran, Amir and Wang, Mea and Krishnamurthy, Diwakar},
  booktitle={Proceedings of the ACM Multimedia Systems Conference 2026},
  pages={191--202}
}

@article{xue2024moeinfinity,
  title={{MoE-infinity: Efficient MoE inference on personal machines with sparsity-aware expert cache}},
  author={Xue, Leyang and Fu, Yao and Lu, Zhan and Mai, Luo and Marina, Mahesh},
  journal={arXiv preprint arXiv:2401.14361},
  year={2024}
}

@inproceedings{cao2025moelightning,
  title={{MoE-lightning: High-throughput MoE inference on memory-constrained GPUs}},
  author={Cao, Shiyi and Liu, Shu and Griggs, Tyler and Schafhalter, Peter and Liu, Xiaoxuan and Sheng, Ying and Gonzalez, Joseph E and Zaharia, Matei and Stoica, Ion},
  booktitle={Proceedings of the 30th ACM International Conference on Architectural Support for Programming Languages and Operating Systems, Volume 1},
  pages={715--730},
  year={2025}
}

@inproceedings{kamahori2025fiddler,
  title={{Fiddler: CPU-GPU orchestration for fast inference of mixture-of-experts models}},
  author={Kamahori, Keisuke and Tang, Tian and Gu, Yile and Zhu, Kan and Kasikci, Baris},
  booktitle={International Conference on Learning Representations},
  volume={2025},
  pages={56099--56115}
}

@inproceedings{liu2023cav3,
  title={{CAV3: Cache-assisted viewport adaptive volumetric video streaming}},
  author={Liu, Junhua and Zhu, Boxiang and Wang, Fangxin and Jin, Yili and Zhang, Wenyi and Xu, Zihan and Cui, Shuguang},
  booktitle={2023 IEEE Conference Virtual Reality and 3D User Interfaces (VR)},
  pages={173--183},
  organization={IEEE}
}

@inproceedings{zhang2022yuzu,
  title={{YuZu : Neural-Enhanced volumetric video streaming}},
  author={Zhang, Anlan and Wang, Chendong and Han, Bo and Qian, Feng},
  booktitle={19th USENIX Symposium on Networked Systems Design and Implementation (NSDI 2022)},
  pages={137--154}
}

@article{qiu2026tutti,
  title={{Tutti: Making SSD-Backed KV Cache Practical for Long-Context LLM Serving}},
  author={Qiu, Shi and Hu, Yifan and Wang, Xintao and Zhu, Wenhao and Yan, Jianqin and Chen, Hao and Xu, Kaiqiang and Chen, Kai and Zhang, Yiming},
  journal={arXiv preprint arXiv:2605.03375},
  year={2026}
}

@inproceedings{qin2025mooncake,
  title={{Mooncake: Trading more storage for less computation}},
  author={Qin, Ruoyu and Li, Zheming and He, Weiran and Cui, Jialei and Ren, Feng and Zhang, Mingxing and Wu, Yongwei and Zheng, Weimin and Xu, Xinran},
  booktitle={23rd USENIX conference on file and storage technologies (FAST 25)},
  pages={155--170},
  year={2025}
}

@inproceedings{liu2024cachegen,
  title={{Cachegen: KV cache compression and streaming for fast large language model serving}},
  author={Liu, Yuhan and Li, Hanchen and Cheng, Yihua and Ray, Siddhant and Huang, Yuyang and Zhang, Qizheng and Du, Kuntai and Yao, Jiayi and Lu, Shan and Ananthanarayanan, Ganesh and others},
  booktitle={Proceedings of the ACM SIGCOMM 2024 Conference},
  pages={38--56}
}

@misc{amdU55C,
  author       = {{AMD}},
  title        = {{AMD Alveo U55C Data Center Accelerator Card}},
  howpublished          = {\url{https://www.amd.com/en/products/accelerators/alveo/u55c/a-u55c-p00g-pq-g.html}},
  note         = {Accessed: 2026-09-04}
}

@misc{intelTofino,
  author       = {{Intel Corporation}},
  title        = {{Intel{\textregistered} Tofino Intelligent Fabric Processors}},
  howpublished          = {\url{https://www.intel.com/content/www/us/en/products/details/network-io/intelligent-fabric-processors/tofino.html}},
  note         = {Accessed: 2025-04-04}
}

@misc{nvidiablue3,
  author       = {{NVIDIA}},
  title        = {{NVIDIA BlueField-3 DPU}},
  howpublished          = {\url{https://resources.nvidia.com/en-us-accelerated-networking-resource-library/datasheet-nvidia-bluefield?lx=LbHvpR&topic=networking-cloud}},
  note         = {Accessed: 2026-09-09}
}

@inproceedings{yang2024_4dgs,
  author    = {Zeyu Yang and Hongye Yang and Zijie Pan and Li Zhang},
  title     = {{Real-Time Photorealistic Dynamic Scene Representation and Rendering
               with {4D} Gaussian Splatting}},
  booktitle = {International Conference on Learning Representations (ICLR)},
  year      = {2024}
}

@INPROCEEDINGS{lapisgs,
  author={Shi, Yuang and Morin, Géraldine and Gasparini, Simone and Ooi, Wei Tsang},
  booktitle={2025 International Conference on 3D Vision (3DV)}, 
  title={{LapisGS: Layered Progressive 3D Gaussian Splatting for Adaptive Streaming}}, 
  year={2025},
  volume={},
  number={},
  pages={991-1000},
  doi={10.1109/3DV66043.2025.00096}}

@article{shi2026evogs,
  author  = {Yuang Shi and Simone Gasparini and G{\'e}raldine Morin and Wei Tsang Ooi},
  title   = {{{EvoGS}: Constructing Continuous-Layered Gaussian Splatting with Evolution Tree for Scalable 3D Streaming}},
  journal = {arXiv preprint arXiv:2606.07179},
  year    = {2026}
}

@inproceedings{lts_3dgs,
author = {Sun, Yuan-Chun and Shi, Yuang and Lee, Cheng-Tse and Zhu, Mufeng and Ooi, Wei Tsang and Liu, Yao and Huang, Chun-Ying and Hsu, Cheng-Hsin},
title = {{LTS: A DASH Streaming System for Dynamic Multi-Layer 3D Gaussian Splatting Scenes}},
year = {2025},
isbn = {9798400714672},
publisher = {Association for Computing Machinery},
address = {New York, NY, USA, \url{https://doi.org/10.1145/3712676.3714445}},
doi = {10.1145/3712676.3714445},
booktitle = {Proceedings of the 16th ACM Multimedia Systems Conference},
pages = {136–147},
numpages = {12},
location = {Stellenbosch, South Africa},
series = {MMSys '25}
}

@inproceedings{montazeri2018homa,
  author    = {Behnam Montazeri and Yilong Li and Mohammad Alizadeh and
               John Ousterhout},
  title     = {{{HOMA}: A Receiver-Driven Low-Latency Transport Protocol Using Network Priorities}},
  booktitle = {Proceedings of the ACM SIGCOMM 2018 Conference},
  pages     = {221--235},
  doi       = {10.1145/3230543.3230564}
}

@inproceedings{handley2017ndp,
  author    = {Mark Handley and Costin Raiciu and Alexandru Agache and
               Andrei Voinescu and Andrew W. Moore and Gianni Antichi and
               Marcin W{\'o}jcik},
  title     = {{Re-architecting Datacenter Networks and Stacks for
               Low Latency and High Performance}},
  booktitle = {Proceedings of the ACM SIGCOMM 2017 Conference},
  pages     = {29--42},
  doi       = {10.1145/3098822.3098825}
}

@inproceedings{cho2017expresspass,
  author    = {Inho Cho and Keon Jang and Dongsu Han},
  title     = {{Credit-Scheduled Delay-Bounded Congestion Control
               for Datacenters}},
  booktitle = {Proceedings of the ACM SIGCOMM 2017 Conference},
  pages     = {239--252},
  doi       = {10.1145/3098822.3098840}
}

@inproceedings{gao2015phost,
  author    = {Peter Xiang Gao and Akshay Narayan and Gautam Kumar and
               Rachit Agarwal and Sylvia Ratnasamy and Scott Shenker},
  title     = {{{pHost}: Distributed Near-Optimal Datacenter Transport
               over Commodity Network Fabric}},
  booktitle = {Proceedings of the 11th ACM Conference on Emerging
               Networking Experiments and Technologies (CoNEXT)},
  pages     = {1--12},
  year      = {2015},
  doi       = {10.1145/2716281.2836086}
}

@inproceedings{arashloo2020tonic,
  author    = {Mina Tahmasbi Arashloo and Alexey Lavrov and
               Manya Ghobadi and Jennifer Rexford and
               David Walker and David Wentzlaff},
  title     = {{Enabling Programmable Transport Protocols in High-Speed {NICs}}},
  booktitle = {17th USENIX Symposium on Networked Systems Design
               and Implementation (NSDI 2020)},
  pages     = {93--109},
  publisher = {USENIX Association}
}

@inproceedings{shashidhara2022flextoe,
  author    = {Rajath Shashidhara and Tim Stamler and
               Antoine Kaufmann and Simon Peter},
  title     = {{{FlexTOE}: Flexible {TCP} Offload with Fine-Grained Parallelism}},
  booktitle = {19th USENIX Symposium on Networked Systems Design
               and Implementation (NSDI 2022)},
  pages     = {87--102},
  publisher = {USENIX Association}
}

@article{mattson1970evaluation,
  author  = {Richard L. Mattson and Jan Gecsei and
             Donald R. Slutz and Irving L. Traiger},
  title   = {{Evaluation Techniques for Storage Hierarchies}},
  journal = {IBM Systems Journal},
  volume  = {9},
  number  = {2},
  pages   = {78--117},
  year    = {1970},
  doi     = {10.1147/SJ.92.0078}
}

@article{fofack2014ttl,
  author  = {Nicaise Choungmo Fofack and Philippe Nain and
             Giovanni Neglia and Don Towsley},
  title   = {{Performance Evaluation of Hierarchical {TTL}-Based Cache Networks}},
  journal = {Computer Networks},
  volume  = {65},
  pages   = {212--231},
  year    = {2014},
  doi     = {10.1016/j.comnet.2014.03.006}
}

@article{Che,
  author  = {Hao Che and Ye Tung and Zhijun Wang},
  title   = {{Hierarchical Web Caching Systems: Modeling, Design
             and Experimental Results}},
  journal = {IEEE Journal on Selected Areas in Communications},
  volume  = {20},
  number  = {7},
  pages   = {1305--1314},
  year    = {2002},
  doi     = {10.1109/JSAC.2002.801752}
}

@inproceedings{zhang2024sieve,
  author    = {Yazhuo Zhang and Juncheng Yang and Yao Yue and
               Ymir Vigfusson and K. V. Rashmi},
  title     = {{{SIEVE} is Simpler than {LRU}: An Efficient Turn-Key
               Eviction Algorithm for Web Caches}},
  booktitle = {21st USENIX Symposium on Networked Systems Design
               and Implementation (NSDI 2024)},
  pages     = {1229--1246},
  publisher = {USENIX Association}
}

@article{scully2018soap,
  author  = {Ziv Scully and Mor Harchol-Balter and Alan Scheller-Wolf},
  title   = {{{SOAP}: One Clean Analysis of All Age-Based Scheduling Policies}},
  journal = {Proceedings of the ACM on Measurement and Analysis of Computing Systems},
  volume  = {2},
  number  = {1},
  pages   = {16:1--16:30},
  year    = {2018},
  doi     = {10.1145/3179419}
}

@standard{ieee8021qbb,
  title        = {{IEEE Standard for Local and Metropolitan Area Networks---Media Access Control (MAC) Bridges and Virtual Bridged Local Area Networks---Amendment 17: Priority-based Flow Control}},
  organization = {IEEE},
  number       = {IEEE Std 802.1Qbb-2011},
  year         = {2011}
}

@inproceedings{zhu2015dcqcn,
  author    = {Yibo Zhu and Haggai Eran and Daniel Firestone and
               Chuanxiong Guo and Marina Lipshteyn and Yehonatan Liron and
               Jitendra Padhye and Shachar Raindel and Mohamad Haj Yahia and
               Ming Zhang},
  title     = {{Congestion Control for Large-Scale {RDMA} Deployments}},
  booktitle = {Proceedings of the ACM SIGCOMM 2015 Conference},
  pages     = {523--536},
  doi       = {10.1145/2785956.2787484}
}

@misc{xilinxOpenNIC,
  author       = {{Xilinx}},
  title        = {{Open-NIC Project}},
  howpublished          = {\url{https://github.com/Xilinx/open-nic}},
  note         = {Accessed: 2026-09-09}
}

@misc{nvidia_gpudirect_rdma,
  author       = {{NVIDIA Corporation}},
  title        = {{GPUDirect RDMA}},
  howpublished = {\url{https://docs.nvidia.com/cuda/gpudirect-rdma/}},
  note         = {NVIDIA CUDA Documentation. Accessed: 2026-09-04}
}

@manual{infiniband_spec,
  title        = {{InfiniBand Architecture Specification, Volume 1, Release 2.1}},
  organization = {{InfiniBand Trade Association}},
  year         = {2026}
}

@manual{rocev2_spec,
  title        = {{Supplement to InfiniBand Architecture Specification,
                   Volume 1, Release 1.2.1, Annex A17:
                   RoCEv2 (IP Routable RoCE)}},
  organization = {{InfiniBand Trade Association}},
  year         = {2014},
  month        = sep
}

@inproceedings{li2023pond,
  author    = {Huaicheng Li and Daniel S. Berger and Lisa Hsu and
               Daniel Ernst and Pantea Zardoshti and Stanko Novakovic and
               Monish Shah and Samir Rajadnya and Scott Lee and
               Ishwar Agarwal and Mark D. Hill and Marcus Fontoura and
               Ricardo Bianchini},
  title     = {{{Pond}: {CXL}-Based Memory Pooling Systems for Cloud Platforms}},
  booktitle = {Proceedings of the 28th ACM International Conference on
               Architectural Support for Programming Languages and
               Operating Systems (ASPLOS)},
  pages     = {574--587},
  year      = {2023},
  doi       = {10.1145/3575693.3578835}
}

@manual{cxl3spec,
  author       = {{Compute Express Link Consortium}},
  title        = {{Compute Express Link Specification}},
  organization = {Compute Express Link Consortium},
  edition      = {Revision 3.0, Version 1.0},
  year         = {2022},
  month        = aug
}

@techreport{satran2004iscsi,
  author      = {Julian Satran and Kalman Meth and
                 Costa Sapuntzakis and Mallikarjun Chadalapaka and
                 Efri Zeidner},
  title       = {Internet Small Computer Systems Interface ({iSCSI})},
  institution = {Internet Engineering Task Force},
  number      = {RFC 3720},
  year        = {2004},
  month       = apr,
  doi         = {10.17487/RFC3720}
}

@techreport{fibrechannel1994,
  author      = {{American National Standards Institute}},
  title       = {Fibre Channel---Physical and Signaling Interface ({FC-PH})},
  institution = {American National Standards Institute},
  number      = {ANSI X3.230},
  year        = {1994}
}

@inproceedings{BurruNVMeCXL,
  author    = {Veerasenareddy Burru and Pradeep Kumar Nalla and Alok Prasad},
  title     = {{Replacing {NVMe} Staging in {LLM} Inference with a
               High-Bandwidth {CXL} Memory Expander with an
               On-Device {DMA} Controller}},
  booktitle = {Proceedings of the ACM SIGCOMM 2026 Conference},
  pages     = {2089--2094},
  publisher = {ACM},
  doi       = {10.1145/3789240.3822568}
}

@inproceedings{MarinosDiskCryptNet,
  author    = {Ilias Marinos and Robert N. M. Watson and
               Mark Handley and Randall R. Stewart},
  title     = {{Disk|Crypt|Net: Rethinking the Stack for
               High-Performance Video Streaming}},
  booktitle = {Proceedings of the ACM SIGCOMM 2017 Conference},
  pages     = {211--224},
  publisher = {ACM},
  doi       = {10.1145/3098822.3098844}
}

@techreport{wessels1997icp,
  author      = {Duane Wessels and K. Claffy},
  title       = {{Application of Internet Cache Protocol (ICP), Version 2}},
  institution = {Internet Engineering Task Force},
  number      = {RFC 2187},
  year        = {1997},
  month       = sep,
  doi         = {10.17487/RFC2187}
}

@misc{nvidia_gpudirect_storage,
  author       = {{NVIDIA Corporation}},
  title        = {{NVIDIA GPUDirect Storage}},
  howpublished = {\url{https://docs.nvidia.com/gpudirect-storage/}},
  note         = {NVIDIA Documentation},
  year         = {2026}
}

@inproceedings{nakamura2020p2pdma,
  author    = {Ryo Nakamura and Yohei Kuga and Kunio Akashi},
  title     = {{How Beneficial Is Peer-to-Peer DMA?}},
  booktitle = {Proceedings of the 11th ACM SIGOPS Asia-Pacific Workshop
               on Systems (APSys)},
  pages     = {25--32},
  year      = {2020},
  publisher = {ACM},
  doi       = {10.1145/3409963.3410491}
}

@article{bergman2018spin,
  author  = {Shai Bergman and Tanya Brokhman and
             Tzachi Cohen and Mark Silberstein},
  title   = {{SPIN}: Seamless Operating System Integration of
             Peer-to-Peer {DMA} Between {SSDs} and {GPUs}},
  journal = {ACM Transactions on Computer Systems},
  volume  = {36},
  number  = {2},
  pages   = {5:1--5:26},
  year    = {2018},
  doi     = {10.1145/3309987}
}

@article{belay2016ix,
  title={The IX operating system: Combining low latency, high throughput, and efficiency in a protected dataplane},
  author={Belay, Adam and Prekas, George and Primorac, Mia and Klimovic, Ana and Grossman, Samuel and Kozyrakis, Christos and Bugnion, Edouard},
  journal={ACM Transactions on Computer Systems (TOCS)},
  volume={34},
  number={4},
  pages={1--39},
  year={2016},
  publisher={ACM New York, NY, USA}
}

@inproceedings{yasukata2016stackmap,
  title={{StackMap: Low-Latency networking with the OS stack and dedicated NICs}},
  author={Yasukata, Kenichi and Honda, Michio and Santry, Douglas and Eggert, Lars},
  booktitle={2016 USENIX Annual Technical Conference (USENIX ATC 16)},
  pages={43--56}
}

@inproceedings{ni2019advancing,
  title={Advancing network function virtualization platforms with programmable NICs},
  author={Ni, Zhen and Liu, Guyue and Afanasev, Dennis and Wood, Timothy and Hwang, Jinho},
  booktitle={2019 IEEE International Symposium on Local and Metropolitan Area Networks (LANMAN)},
  pages={1--6}
}



\appendix

\section{Appendix}

\subsection{Control Logic Implementation Details}
\label{app:cl_details}
\noindent\textbf{Request Frontend.}
The request frontend receives object-level metadata from the network logic that consists of an \texttt{OpType}, an \texttt{ObjectID}, and operation fields: a \texttt{SegmentID} for a \texttt{store} request, or a descriptor specifying the segment range or object subset for a \texttt{fetch} request. Using \texttt{OpType}, the request frontend determines the requested operation. Some metadata-control operations, including object deletion, replacement, request forwarding, and ownership updates, modify the \texttt{ObjDir} but do not necessarily need SSD access.
For a \texttt{store} request, the request frontend forwards the object metadata to the \texttt{ObjDir} and asks it to find an existing object record or allocate a new slot to store the object on the SSD. Similarly, for a \texttt{fetch} request, it asks the \texttt{ObjDir} to check whether the object and requested segments are available. 

\subsection{Access Logic Implementation Details}
\label{app:al_details}
\noindent\textbf{Scheduling object requests.} The Request Scheduler depicted in Fig.~\ref{fig:access_logic} receives SSD access descriptors from the control logic and allocates one entry in the Request Context Table for each request. 
This entry stores the object request context, i.e., a request ID, object descriptor, next segment to issue, remaining segments, count of in-flight commands, i.e., the number of NVMe commands that have been issued but not yet completed, and a network pacing state that is used by the network logic (\S~\ref{sec:network_logic}).

\noindent\textbf{NVMe Engine and Command Contexts.}
As each NVMe completion reports only the command ID, not the original object request ID, the NVMe engine needs to create an entry in the NVMe command table indexed by the command ID to keep the mapping from command IDs to object IDs. 
Specifically, each entry stores the object request ID, operation type, object segment, segment buffer pointer, and command status. 
When the command completion arrives, the access logic uses the NVMe command table to identify which request and segment the completed command belongs to.




\end{document}